\documentclass[a4paper,onecolumn,11pt,unpublished]{quantumarticle}
\pdfoutput=1
\usepackage[T1]{fontenc}

\usepackage{amsmath,amssymb,amsthm}
\usepackage{bm}
\usepackage{graphicx}
\usepackage{booktabs}
\usepackage{subfig}
\usepackage{xcolor}
\usepackage{xurl}
\usepackage{tikz}
\usetikzlibrary{quantikz2,calc,arrows.meta}
\usepackage[ruled,vlined,linesnumbered]{algorithm2e}
\usepackage[numbers,sort&compress]{natbib}

\usepackage[colorlinks=true,linkcolor=blue!50!black,citecolor=blue!50!black,urlcolor=blue!50!black]{hyperref}
\usepackage{cleveref}
\makeatletter\AddToHook{cmd/nl/after}{\gdef\@currentcounter{AlgoLine}}\makeatother

\newsavebox{\ruledbox}
\newenvironment{ruledtabular}
  {\begin{lrbox}{\ruledbox}\ignorespaces}
  {\unskip\end{lrbox}\centering\begin{tabular}{@{}c@{}}\toprule\usebox{\ruledbox}\\\bottomrule\end{tabular}\par}
\newcommand{\colrule}{\midrule}

\newtheorem{theorem}{Theorem}
\newtheorem{lemma}{Lemma}
\newtheorem{proposition}{Proposition}
\newtheorem{corollary}{Corollary}
\crefname{corollary}{Corollary}{Corollaries}
\theoremstyle{remark}

\newcommand{\F}{\mathbb{F}}
\newcommand{\C}{\mathbb{C}}
\newcommand{\R}{\mathbb{R}}
\newcommand{\Z}{\mathbb{Z}}
\newcommand{\SU}{\mathrm{SU}}
\newcommand{\U}{\mathrm{U}}
\newcommand{\PU}{\mathrm{PU}}
\newcommand{\tr}{\operatorname{tr}}
\newcommand{\diag}{\operatorname{diag}}
\newcommand{\Pol}{\operatorname{pol}}
\newcommand{\deggg}{\deg_2}

\tikzset{muxnode/.style={draw,fill=white,shape=rectangle,minimum size=0.16cm,inner sep=0pt},
  circuitgroup/.style={dashed,rounded corners=2pt,inner xsep=1pt,inner ysep=2pt,draw=blue!50!black}}
\newcommand{\wiresep}{2.2em}
\tikzcdset{
  three wires/.style={row sep={#1,between origins},
    baseline={([yshift=-axis_height]\tikzcdmatrixname-2-1.center)}},
  three wires/.default=\wiresep,
  two wires/.style={row sep={#1,between origins},
    baseline={([yshift=-axis_height]$(\tikzcdmatrixname-1-1.center)!0.5!(\tikzcdmatrixname-2-1.center)$)}},
  two wires/.default=\wiresep}
\newcommand{\circuitstrut}{\rule[-3.3em]{0pt}{0pt}}
\NewExpandableDocumentCommand{\mux}{m}{|[muxnode]| {}\wire[#1]{q}}
\newcommand{\grouplabel}[1]{\textcolor{blue!50!black}{#1}}

\begin{document}

\title{On the Problem of Three-Qubit Unitary Synthesis with CNOT Gates}

\author{Zhaohui Yang}
\email{zhaohui@ucsb.edu}
\author{Ruiyun Zhang}
% \email{rzhangej@connect.ust.hk}
\affiliation{\href{https://ror.org/00q4vv597}{The Hong Kong University of Science and Technology}, Hong Kong}
\author{Yingjian Liu}
% \email{yingjian@lorentz.leidenuniv.nl}
\affiliation{Instituut-Lorentz for Theoretical Physics, \href{https://ror.org/027bh9e22}{Leiden University}, 2300 RA Leiden, The Netherlands}
\author{Yuan Xie}
% \email{yuanxie@ust.hk}
\affiliation{\href{https://ror.org/00q4vv597}{The Hong Kong University of Science and Technology}, Hong Kong}

% \date{December 25, 2026}

\begin{abstract}
Exact synthesis of an arbitrary three-qubit unitary using CNOT and single-qubit gates requires 14 CNOTs in the
worst case---a sharp bound recently proved for two fixed patterns---whereas constructive
methods still require at least 17. Here we lower the constructive upper bound to 16 CNOTs and generalize
the topological theory of universal 14-CNOT patterns. Our constructive algorithm restricts the pivot-frame spectral
conditions to the algebraic curve where one unitary block is singular, reducing both equations to a root of a cubic
polynomial lying on the unit circle. Exchanging orthogonal pivot frames maps the interior root count $N$ to $3-N$,
guaranteeing a solution for every unitary and turning frame finding into a one-dimensional bisection without fitting
circuit angles; the remaining block-diagonal core is synthesized in closed form with 8 CNOTs. The algorithm
succeeded on all 15{,}619 Haar-random, structured, and near-singular unitaries tested. For universality analysis of 14-CNOT circuits, quotienting out single-qubit input gates lowers
the mod-two degree calculation from dimension 63 to 54 and shrinks its finite-field recurrence by a factor of $6^3$.
This proves that all 24{,}576 patterns without consecutive CNOTs on the same qubit pair are universal. Extending the
analysis to all $3^{14}$ patterns, we prove that 547{,}224 are universal and rule out more than two thirds by
parameter bounds, leaving the rest open.
\end{abstract}

\maketitle

\section{Introduction}

What is the minimal worst-case number of CNOT gates required to synthesize an arbitrary three-qubit unitary exactly,
when arbitrary single-qubit gates are free and no ancillas or measurements are used? For two qubits, the exact answer
is 3 \cite{vidal2004universal,shende2004minimal}. For three qubits, parameter counting yields a lower bound of
14 \cite{shende2004minimal}: a circuit with $k$ CNOTs carries at most $4k+9$ effective parameters, which falls
short of $\dim\PU(8)=63$ whenever $k\le 13$. Dong and Fan \cite{dong2026exact} recently settled this long-standing
problem \cite{qiqcop,physicscommons3515} by proving that 14 CNOTs suffice for two fixed CNOT patterns. Their
topological proof establishes existence, however, without providing a constructive procedure to derive optimal or near-optimal circuits.

Constructive synthesis methods remain above the 14-CNOT optimum. The quantum Shannon decomposition requires
20 CNOTs \cite{shende2006synthesis}, the block-ZXZ decomposition takes 19 \cite{krol2024beyond}, and Kang
and Oh achieve 17 up to a permutation matrix and a diagonal gate, and 19 exactly \cite{kang2026quantum}. To our knowledge, the
lowest exact constructive count is 17, achieved by Qcircuits \cite{tahir2026qcircuits} via matrix
factorizations and one-variable searches. In contrast, approximate synthesis methods based on structural search over gate arrangements \cite{ashhab2022numerical,ashhab2024quantum,davis2020towards,smith2023leap,bqskit} and on parameter fitting for prescribed templates \cite{wierichs2025unitary,gomathi2026gradient}
reach 14 CNOT or CZ gates for generic unitaries.
Yet such methods minimize a distance over all circuit parameters, lack worst-case guarantees, and
often slow down or fail near structured gates. Two complementary gaps therefore persist: (1) narrowing the constructive
bound below 17 CNOTs, and (2) determining which 14-CNOT patterns are universal beyond two isolated patterns.

In \Cref{sec:sixteen}, we close part of the constructive gap by giving an algorithm that synthesizes every three-qubit
unitary with at most 16 CNOTs, guaranteed by \Cref{thm:sixteen}. Building on the paired-spectrum reduction of Yu and Qian
\cite{yu2026sixteen}, we restrict the single-qubit pivot frames to the algebraic curve on which one $4{\times}4$ block
of the unitary is singular. Along this curve, both spectral conditions collapse to a root of a single cubic polynomial
crossing the unit circle. Because replacing both frames by their orthogonal complements maps the number $N$ of roots
inside the circle to $3-N$, an odd-parity jump is guaranteed, turning frame discovery into a one-dimensional bisection
(\Cref{prop:search}) without fitting circuit angles. We pair this with a closed-form 8-CNOT synthesis for arbitrary
block-diagonal gates (\Cref{prop:eight}) and a closed-form shortcut for gates of operator Schmidt rank at most two (\Cref{sec:controlled}). Unlike search-based optimizers, \Cref{alg:sixteen} solves only two spectral equations on
four frame parameters before computing all gates via standard matrix factorizations. An empirical 15-CNOT variant
is further outlined in \Cref{app:fifteen}.

In \Cref{sec:fourteen}, we turn to the optimality analysis of 14-CNOT circuits. Rather than tracking all 63 rotation parameters as
in Ref.~\cite{dong2026exact}, we divide out the nine-dimensional local input group and work on a 54-dimensional
quotient manifold. This reduction compresses the finite-field recurrence for the mod-two topological degree by a factor
of $6^3$, down to 13{,}440 states. Beyond giving the compact, self-contained proof for the alternating linear and cyclic patterns \cite{dong2026exact},
the smaller state space enables a systematic analysis of fixed patterns: we prove that
every 14-CNOT pattern with no two consecutive CNOTs on the same qubit pair is universal (\Cref{thm:lists},
24{,}576 patterns, subsuming both patterns of Ref.~\cite{dong2026exact} and the three-qubit boundary of Madden and
Simonetto's conjecture \cite{madden2022best}). The same holds if one pair occurs twice in a row at a single place in the
pattern (\Cref{cor:repetition}, $184{,}320$ patterns in total). In \Cref{sec:taxonomy}, we classify all
$3^{14}=4{,}782{,}969$ patterns:
$547{,}224$ are proved universal, $3{,}278{,}649$ are excluded by parameter-deficiency obstructions
(\Cref{prop:excluded}), and $957{,}096$ remain open.

Finally, \Cref{sec:numerics} benchmarks \Cref{alg:sixteen} against both search-based synthesis and 17-CNOT
Qcircuits across Haar-random, structured, and near-singular regimes. All code and data are available on GitHub~\cite{yang2026su8syncnot}.

% Throughout, matrices act on $\C^2\otimes\C^2\otimes\C^2$ with wire $a$ as the first tensor factor, followed by $b$ and
% $c$. Matrix products are written in operator order (rightmost factor acting first), whereas circuit diagrams read from
% left to right. The Pauli matrices are $X,Y,Z$, with $X_j$ acting on wire $j$, and $H$ denotes the Hadamard gate.

\section{Constructive 16-CNOT synthesis}
\label{sec:sixteen}

\begin{figure}[t]
\centering
\subfloat[Cosine-sine decomposition\label{fig:csd}]{\input{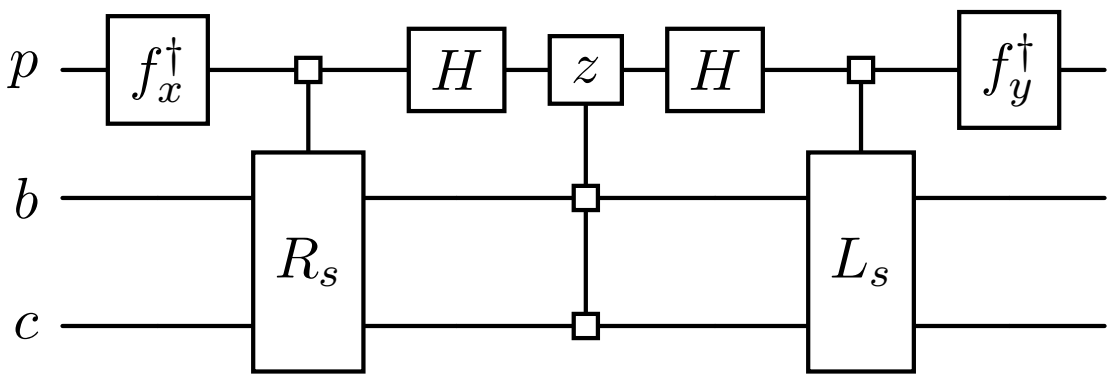}}
\hfil
\subfloat[Paired-spectrum reduction\label{fig:demuxed}]{\input{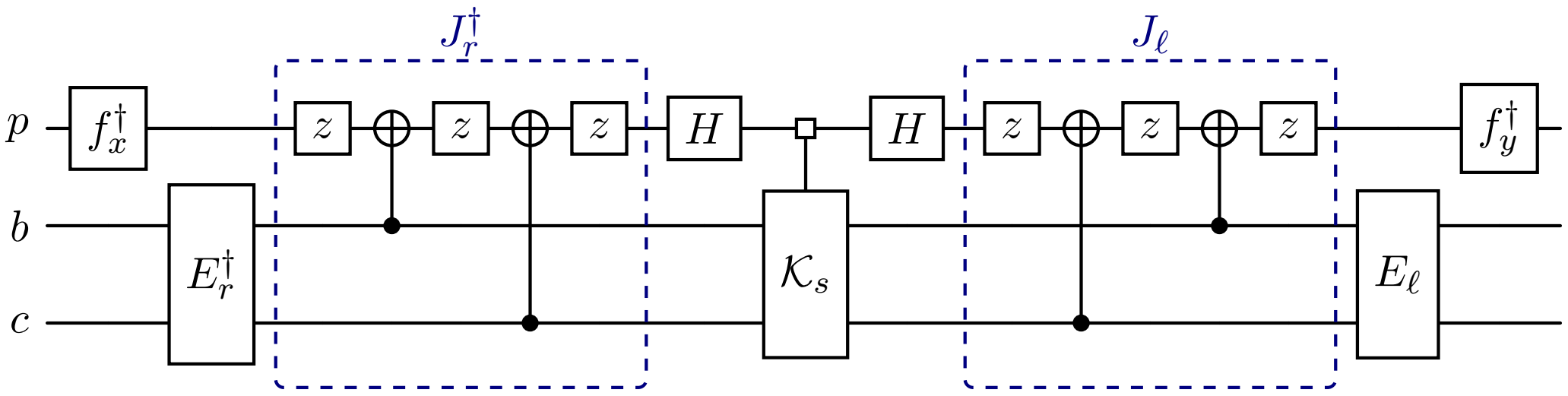}}
\par\medskip
\subfloat[16-CNOT circuit template\label{fig:template}]{\resizebox{\textwidth}{!}{\input{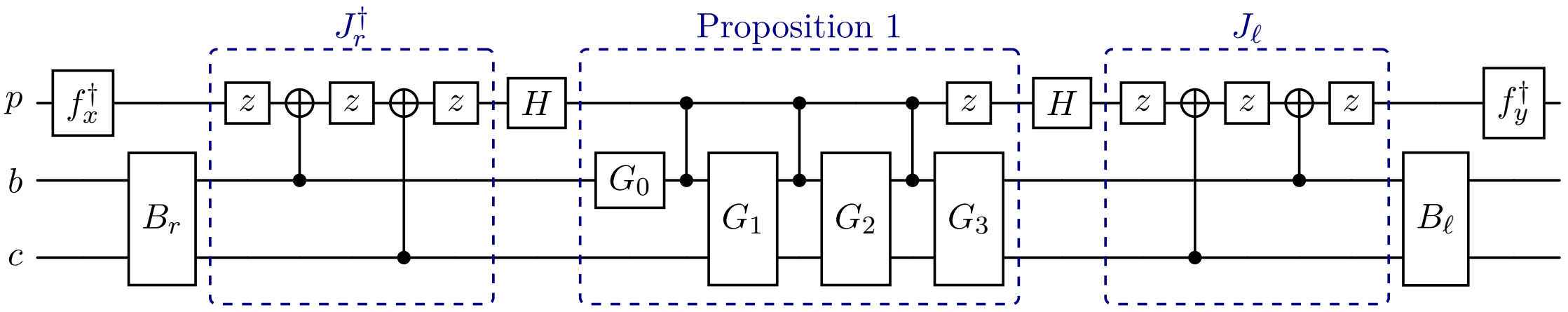}}}
\caption{Construction of a 16-CNOT circuit for $U$, with pivot $p$ on top; gates labeled $z$ denote $Z$ rotations with
distinct angles. (a)~Pivot frames $f_x,f_y$ and \Cref{eq:csd}. (b)~When $V$ and $W$ have paired spectra, each outer
multiplexor reduces to a two-qubit gate and 2 CNOTs onto $p$ (\Cref{eq:factored}), with its inner two-qubit factor
absorbed into $\mathcal K$. (c)~Extracting $D(t)$ rotations into $\mathcal K$ leaves $B_r$ and $B_\ell$ (2 CNOTs each),
and $\mathcal K$ decomposes via \Cref{prop:eight} into three CZ gates and $G_0,\dots,G_3$, costing $0,1,2,2$ CNOTs
respectively.}
\label{fig:steps}
\end{figure}

\begin{figure}[t]
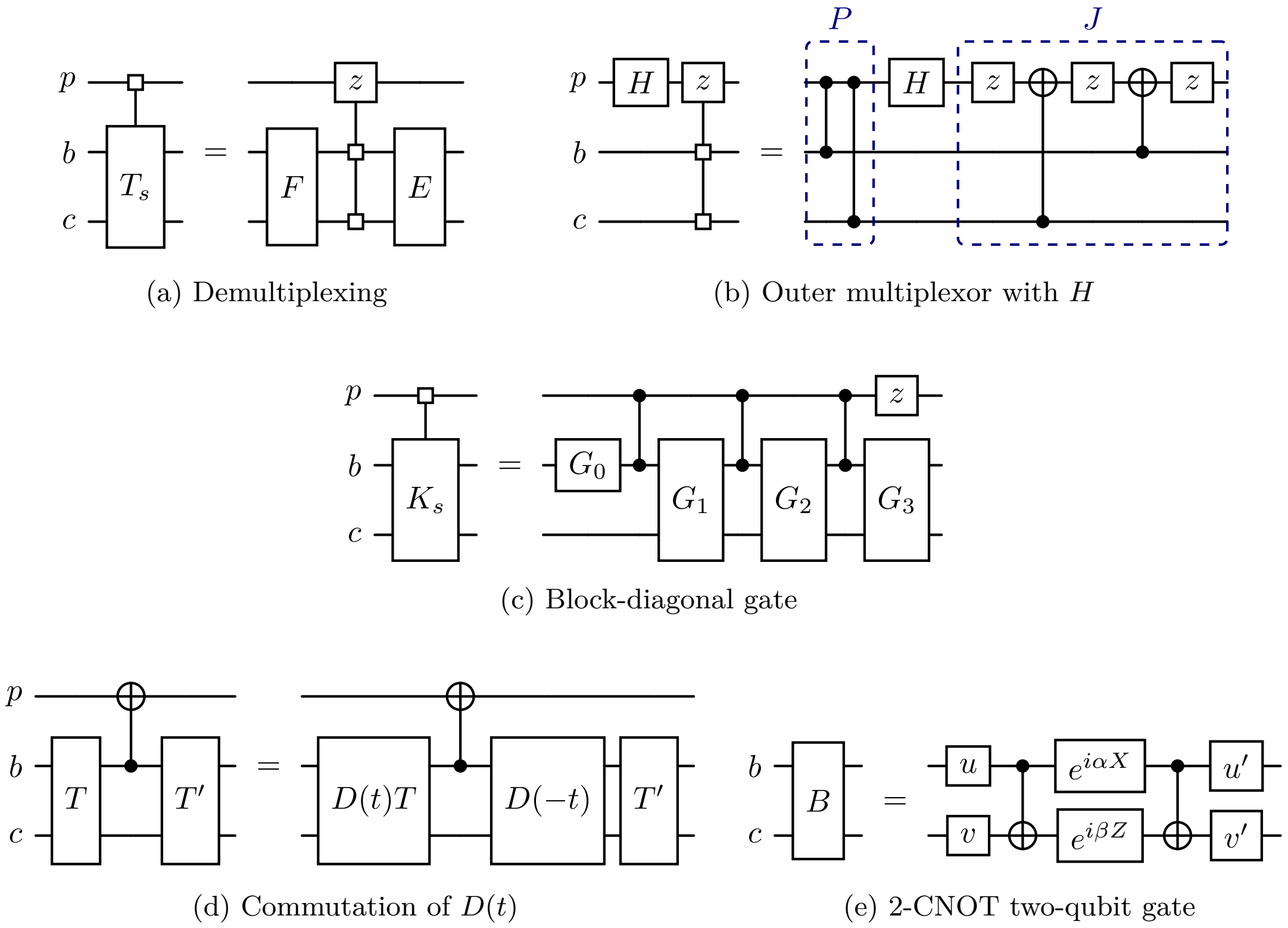

\centering
\small
\subfloat[Demultiplexing\label{fig:demux}]{\input{circuits/demux}\circuitstrut}
\hfil
\subfloat[Outer multiplexor with $H$\label{fig:outer}]{\input{circuits/outer}\circuitstrut}
\par\medskip
\subfloat[Block-diagonal gate\label{fig:middle}]{\input{circuits/middle}}
\par\medskip
\subfloat[Commutation of $D(t)$\label{fig:pass}]{\input{circuits/pass}\circuitstrut}
\hfil
\subfloat[2-CNOT two-qubit gate\label{fig:block}]{\raisebox{-0.5\dimexpr\wiresep}{\input{circuits/block}}\circuitstrut}
\caption{Circuit identities underlying \Cref{fig:steps}. (a)~\Cref{eq:demux}. (b)~\Cref{eq:outer}, where the correction
$P$ consists of two CZ gates absorbed into $\mathcal K$ at no cost. (c)~\Cref{prop:eight}. (d)~Extracting
$D(t)=e^{itZ\otimes Z}$ commutes across CNOTs targeting the pivot. (e)~Realization for any two-qubit unitary $T$ with
real $\tau(T)$.}
\label{fig:identities}
\end{figure}

To synthesize a target unitary $U\in\U(8)$ with 16 CNOTs, we single out one qubit as the \emph{pivot} $p$ and
permute the tensor factors so that $p$ comes first, with $b$ and $c$ denoting the other two qubits. We write
$H_p=H\otimes I_4$, $Z(t)=e^{itZ}$ on the pivot, and $D(t)=e^{itZ\otimes Z}$ on $b,c$. Let $N_b$ and $N_c$ denote CNOTs
targeting $p$ and controlled by $b$ and $c$, respectively. In circuit diagrams, an open square on a wire denotes a
multiplexor, applying a conditional gate selected by the basis state of that wire. \Cref{fig:steps} summarizes the
three-stage decomposition, and \Cref{fig:identities} collects the circuit identities it employs.

\begin{theorem}\label{thm:sixteen}
For every $U\in\U(8)$ and each choice of the pivot, there exists a circuit implementing $U$ with 16 CNOTs of the
form shown in \Cref{fig:template}. Moreover, its pivot frames can be chosen so that the block $A$ of \Cref{eq:blocks}
is singular.
\end{theorem}

We first show how two spectral conditions on the pivot frames reduce the synthesis to 16 CNOTs via matrix
factorizations (\Cref{sec:reduction,sec:eight}), then prove that suitable frames exist for every $U$ via a cubic
root-counting invariant (\Cref{sec:existence}), and finally turn that invariant into a one-dimensional synthesis
algorithm (\Cref{sec:algorithm,sec:controlled}).

\subsection{Reduction via paired spectra}
\label{sec:reduction}

Choose input and output single-qubit frames $f_x,f_y\in\SU(2)$ on the pivot with first column $x=(x_1,x_2)$ and first
row $y=(y_1,y_2)$, completed by $x^\perp=(-\bar x_2,\bar x_1)$ and $y^\perp=(-\bar y_2,\bar y_1)$. Transforming $U$
gives
\begin{equation}\label{eq:blocks}
U'=(f_y\otimes I_4)\,U\,(f_x\otimes I_4)=\begin{pmatrix}A&B\\C&D\end{pmatrix}.
\end{equation}
Only the projective lines spanned by $x$ and $y$ in $\C P^1$ affect the conditions below, because scalar phases on $x$
or $y$ merely rescale the operators $V$ and $W$; the frames therefore carry four real degrees of freedom. Applying the
cosine-sine decomposition \cite{paige1994history} yields
\begin{equation}\label{eq:csd}
U'=\diag(L_0,L_1)\,H_pMH_p\,\diag(R_0,R_1),
\end{equation}
where $M=\diag(Q+iS,Q-iS)$, $L_s,R_s\in\U(4)$, and $Q,S$ are nonnegative diagonal matrices satisfying $Q^2+S^2=I_4$
(so $H_pMH_p=\begin{psmallmatrix}Q&iS\\iS&Q\end{psmallmatrix}$). We associate to the outer multiplexors their relative
operators
\begin{equation}\label{eq:relative}
V=L_0L_1^\dagger,\qquad W=R_0^\dagger R_1.
\end{equation}
A matrix $T\in\U(4)$ is said to have a \emph{paired spectrum} if its eigenvalues take the form
$e^{i\varphi}\{e^{\pm iu},e^{\pm iv}\}$. The reduction from paired spectra to 16 CNOTs---encompassing the next
two lemmas and \Cref{eq:count}---is due to Yu and Qian \cite{yu2026sixteen}; we include brief proofs for completeness.

\begin{lemma}\label{lem:paired}
A unitary $T\in\U(4)$ has a paired spectrum if and only if $(\tr T)^2/\sqrt{\det T}$ is real.
\end{lemma}

\begin{proof}
If $T$ has a paired spectrum, then $\tr T=2e^{i\varphi}(\cos u+\cos v)$ and $\sqrt{\det T}=\pm e^{2i\varphi}$, so the
ratio is real. Conversely, rescaling $T$ into $\SU(4)$ by a fourth root of $\det T$ yields a real or purely imaginary
trace; multiplying by $i$ in the latter case preserves unit determinant and makes the characteristic polynomial
$\lambda^4-a\lambda^3+b\lambda^2-\bar a\lambda+1$ real (since $b\in\R$ whenever $\det=1$). Non-real eigenvalues thus
come in conjugate pairs, and unit determinant forces $\pm 1$ to appear with even multiplicity.
\end{proof}

\begin{lemma}\label{lem:outer}
Let $T_0,T_1\in\U(4)$ and write $T_0T_1^\dagger=E\Delta^2E^\dagger$ with $E\in\U(4)$ and $\Delta$ diagonal unitary.
Then
\begin{equation}\label{eq:demux}
\diag(T_0,T_1)=(I_2\otimes E)\,\diag(\Delta,\Delta^\dagger)\,(I_2\otimes F),
\end{equation}
with $F=\Delta E^\dagger T_1$. If $T_0T_1^\dagger$ has a paired spectrum $e^{2i\phi}\{e^{\pm iu},e^{\pm iv}\}$, the
columns of $E$ and square roots in $\Delta$ can be chosen so that
$\Delta_{bc}=\exp i[\phi+(-1)^bq+(-1)^{b+c}r]$ with $q=(u+v)/4$ and $r=(u-v)/4$, in which case
\begin{equation}\label{eq:outer}
\diag(\Delta,\Delta^\dagger)H_p=JH_pP,
\end{equation}
where $J=Z(\phi)N_bZ(q)N_cZ(r)$ and $P=\diag(I_4,Z\otimes Z)$.
\end{lemma}

\begin{proof}
\Cref{eq:demux} holds blockwise. On computational basis sector $bc$, commuting the two CNOTs to the right turns $J$
into $Z(\phi+(-1)^bq+(-1)^{b+c}r)X^{b+c}$, while $P$ acts on the pivot as $Z^{b+c}$; since $XH=HZ$, both sides of
\Cref{eq:outer} agree on every sector.
\end{proof}

Applying \Cref{lem:outer} to $\diag(L_0,L_1)H_p$ and (via the adjoint) to $H_p\diag(R_0,R_1)$ transforms \Cref{eq:csd},
whenever $V$ and $W$ have paired spectra, into
\begin{equation}\label{eq:factored}
\begin{aligned}
U'&=(I_2\otimes E_\ell)\,J_\ell H_p\,\mathcal K\,H_pJ_r^\dagger\,(I_2\otimes E_r^\dagger),\\
\mathcal K&=P(I_2\otimes F_\ell)M(I_2\otimes F_r^\dagger)P,
\end{aligned}
\end{equation}
where $J_\ell$ and $J_r^\dagger$ use 2 CNOTs each and $\mathcal K=\diag(\mathcal K_0,\mathcal K_1)$ is block diagonal
on the pivot.

To reduce the outer two-qubit unitaries $E_\ell$ and $E_r^\dagger$ from 3 CNOTs to 2, recall that for
$T\in\U(4)$ normalized to $\det T=1$, the invariant
\begin{equation}
\tau(T)=\tr(TJ_0T^{\mathsf T}J_0),\qquad J_0=Y\otimes Y,
\end{equation}
is real if and only if $T$ can be implemented with at most 2 CNOTs \cite[Proposition~III.3]{shende2004recognizing}
(realized by \Cref{fig:block}). Since $\tau(T^\dagger)=\overline{\tau(T)}$, the same holds for $T^\dagger$. Any
two-qubit gate becomes 2-CNOT realizable after extracting a diagonal $Z\otimes Z$ rotation.

\begin{lemma}\label{lem:extract}
For $T\in\SU(4)$ let $\widetilde T=TJ_0T^{\mathsf T}J_0$. Then
$\tau(D(t)T)=\cos 2t\,\tr\widetilde T+i\sin 2t\,\tr(Z\otimes Z\,\widetilde T)$, so $D(t)T$ takes at most 2 CNOTs for
$t=\tfrac12\operatorname{atan2}(-\operatorname{Im}\tr\widetilde T,\operatorname{Re}\tr(Z\otimes Z\,\widetilde T))$.
\end{lemma}

\begin{proof}
Because $D(t)$ is symmetric and commutes with $J_0$, cyclicity of the trace yields
$\tau(D(t)T)=\tr(D(t)^2\widetilde T)$ with $D(t)^2=\cos 2t\,I+i\sin 2t\,Z\otimes Z$. Its imaginary part vanishes at
the stated $t$ (or identically if both arguments are zero).
\end{proof}

Choosing $t_r$ and $t_\ell$ by \Cref{lem:extract} makes $B_r=D(t_r)E_r^\dagger$ and $B_\ell=E_\ell D(t_\ell)$ cost at
most 2 CNOTs each. The compensating gates $D(-t_r)$ and $D(-t_\ell)$ commute past $J_r^\dagger$, $J_\ell$, and $H_p$
(\Cref{fig:pass}) and are absorbed into the block-diagonal core $\mathcal K$. Implementing $\mathcal K$ with 8 CNOTs via \Cref{prop:eight} below yields a total of
\begin{equation}\label{eq:count}
2+2+8+2+2=16
\end{equation}
CNOTs: 9 on $b,c$, 5 on $p,b$, and 2 on $p,c$. To prove \Cref{thm:sixteen}, it remains to give the 8-CNOT
decomposition of $\mathcal K$ and establish the existence of paired-spectrum pivot frames.

\subsection{Closed-form 8-CNOT block-diagonal synthesis}
\label{sec:eight}

Some block-diagonal three-qubit gates require 8 CNOTs \cite{yu2026sixteen}. That 8 always suffice was shown by a
topological existence argument \cite{yu2026sixteen}, and Qcircuits \cite{tahir2026qcircuits} implements a closed-form
construction from three reflections. We give a self-contained proof of such a construction, which uses only eigenvalue
decompositions and linear equations and needs no separate treatment of degenerate spectra.

\begin{proposition}\label{prop:eight}
Let $K_0,K_1\in\U(4)$ and $\Pi=Z\otimes I_2$. There exist $G_0,\dots,G_3\in\U(4)$ and $\varphi\in\R$ such that
\begin{equation}\label{eq:eight}
K_0=G_3G_2G_1G_0,\qquad K_1=e^{i\varphi}\,G_3\Pi G_2\Pi G_1\Pi G_0,
\end{equation}
where $G_0$ is a single-qubit gate on $b$, $G_1$ takes 1 CNOT, and $G_2,G_3$ take 2 CNOTs each. Thus
$\diag(K_0,K_1)$ admits an 8-CNOT circuit (\Cref{fig:middle}) computed in closed form.
\end{proposition}

\begin{proof}
Set $e^{i\varphi}=\det(K_0^\dagger K_1)^{1/4}$ and $T=e^{-i\varphi}K_0^\dagger K_1\in\SU(4)$. Writing $M_1=G_0$,
$M_2=G_1G_0$, and $M_3=G_2G_1G_0$, \Cref{eq:eight} is equivalent to $K_0=G_3M_3$ together with the reflection
factorization
\begin{equation}\label{eq:reflections}
T=R_3R_2R_1,\qquad R_j=M_j^\dagger\Pi M_j.
\end{equation}
Each controlled-$\Pi$ is a CZ gate on $p,b$, giving $3+0+1+2+2=8$ CNOTs once the gate costs are verified.

We construct $R_1,R_2,R_3$ via the standard double cover $\rho:\SU(4)\to\mathrm{SO}(6)$. The antisymmetric matrices
$\sigma Y\otimes Y$ and $iY\otimes\sigma Y$ ($\sigma\in\{X,Y,Z\}$) span orthogonal three-dimensional real subspaces
$E_b$ and $E_c$ of $\R^6=E_b\oplus E_c$, on which $\rho(T)(\eta)=T\eta T^{\mathsf T}$ acts as a rotation whose
eigenvalues are the pairwise products of those of $T$. Local gates on $b$ and $c$ rotate $E_b$ and $E_c$ separately.
The rotation $\rho(\Pi)$ fixes the plane $E_0=\mathrm{span}_\R\{XY\otimes Y,YY\otimes Y\}\subset E_b$ and acts as $-1$
on $E_0^\perp$. Hence $R=\pm g^\dagger\Pi g$ ($g\in\SU(4)$) if and only if $\rho(R)$ fixes a plane $\rho(g)^{-1}E_0$
and equals $-1$ on its complement; any sign is absorbed into $g$ via $(X\otimes I)\Pi(X\otimes I)=-\Pi$.

\emph{Factorization.} Choose a unit vector $\bm n\in\R^3$ orthogonal to the vector
$(\operatorname{Im}\tr(T(\sigma\otimes I)))_{\sigma\in\{X,Y,Z\}}$, and set $R_1=\bm n\cdot\bm\sigma\otimes I
=G_0^\dagger\Pi G_0$ for a single-qubit gate $G_0$ on $b$. Then $T'=TR_1\in\SU(4)$ has real trace and hence, by the
proof of \Cref{lem:paired}, eigenvalues $e^{\pm iu},e^{\pm iv}$. Consequently $\rho(T')$ fixes one plane and rotates
two mutually orthogonal planes $E_1,E_2$. Since $\dim(E_1\oplus E_2)+\dim E_b=7>6$, these subspaces share a unit
vector $e$. Let $E'$ be spanned by unit vectors along the projections of $e$ onto $E_1$ and $E_2$ (taking any unit
vector in a plane whose projection vanishes), so $e\in E'$, and let $R_2$ be the conjugate of $\Pi$ associated with
$E'$. On each of $E_1,E_2$, $\rho(T'R_2)$ is a reflection followed by a rotation---again a reflection---while acting as
$-1$ on the fixed plane of $\rho(T')$. Thus $R_3=T'R_2$ is also a conjugate of $\Pi$ (up to an absorbed sign), and
$R_j^2=I$ yields \Cref{eq:reflections}.

\emph{Gate $G_1$.} Write $E'=\mathrm{span}_\R\{e,e_\perp\}$ with $e\in E_b$ and $e_\perp\perp e$. Local gates map $e$
to the first axis of $E_b$ and $e_\perp$ into the span of the second axis of $E_b$ and third axis of $E_c$. A single-CNOT gate
$D(\pi/4)$ rotates the third axes of $E_b$ and $E_c$ into each other while fixing the other four, mapping $E'$ into
$E_b$, after which a local gate maps it to $E_0$. The resulting $M_2$ satisfies $R_2=M_2^\dagger\Pi M_2$, and
$G_1=M_2G_0^\dagger$ costs 1 CNOT.

\emph{Gates $G_2$ and $G_3$.} Pick any $M_3\in\SU(4)$ from the eigenspaces of $R_3$ with $R_3=M_3^\dagger\Pi M_3$.
Since $\diag(w,I_2)$ commutes with $\Pi$ for every $w\in\SU(2)$, replacing $M_3$ by $\diag(w,I_2)M_3$ yields
\begin{equation}\label{eq:spare}
G_2=\diag(w,I_2)M_3M_2^\dagger,\qquad G_3=K_0M_3^\dagger\diag(w,I_2)^\dagger.
\end{equation}
Writing $w=w_0I+i(w_1X+w_2Y+w_3Z)$, the off-diagonal structure of the first factor $Y$ in $J_0=Y\otimes Y$ implies
that $\diag(w,I_2)^{\mathsf T}J_0\diag(w,I_2)$ is linear in $w$, while $\det\diag(w,I_2)=1$ leaves the normalization
of $\tau$ unchanged. Hence $\operatorname{Im}\tau(G_2)$ and $\operatorname{Im}\tau(G_3)$ are homogeneous linear forms
in $(w_0,w_1,w_2,w_3)\in\R^4$, which necessarily share a zero on $S^3$. At this $w$, both $G_2$ and $G_3$ take at most
2 CNOTs.
\end{proof}

\subsection{Existence of paired-spectrum frames}
\label{sec:existence}

For certain structured unitaries, such as Toffoli, CCZ, and Fredkin, no pivot frames with invertible blocks $A$
and $B$ simultaneously give paired spectra for $V$ and $W$ (\Cref{prop:obstruction} in \Cref{app:sixteen}). We
therefore restrict the search to frames where $A$ is singular. Define the algebraic curves
$\mathcal A=\{\xi=(x,y)\in\C P^1\times\C P^1:\det A=0\}$ and $\mathcal B=\{\xi:\det B=0\}$. Because $\det A$ has
bidegree $(4,4)$ in $(x,y)$, a generic $y$ has four points of $\mathcal A$ above it. The following genericity result
is due to Yu and Qian \cite[Sec.~4]{yu2026sixteen}; a self-contained proof is given in \Cref{app:sixteen}.

\begin{lemma}\label{lem:generic}
For almost every $U\in\U(8)$, the curve $\mathcal A$ is smooth and connected, $A$ has rank three at every point of
$\mathcal A$, and $\mathcal A\cap\mathcal B$ is finite.
\end{lemma}

Removing the finitely many points of $\mathcal A\cap\mathcal B$ leaves the connected punctured curve
$\mathcal A^\circ=\mathcal A\setminus\mathcal B$.

\emph{Cubic polynomial on $\mathcal A^\circ$.} At any $\xi\in\mathcal A^\circ$, order the diagonal entries of $Q$ so
that $Q_{44}=0$, while all remaining entries of $Q$ and all entries of $S$ are strictly positive. The cosine-sine
decomposition \eqref{eq:csd} is then unique up to changes that leave $V$ and $W$ invariant and up to a single phase freedom
$z\in\C$, $|z|=1$, multiplying the last column of $L_0$ by $z$ and the last row of $R_1$ by $\bar z$. Thus
\begin{equation}\label{eq:circle}
V(z)=L_0\diag(1,1,1,z)L_1^\dagger,\qquad
W(z)=R_0^\dagger\diag(1,1,1,\bar z)R_1.
\end{equation}
Let $\alpha_0$ and $\alpha_1$ denote the sum of the first three diagonal entries and the fourth diagonal entry of
$L_1^\dagger L_0$, and let $\beta_0$ and $\beta_1$ denote the corresponding quantities for $R_1R_0^\dagger$, so that
$\tr V(z)=\alpha_0+\alpha_1 z$ and $\tr W(z)=\beta_0+\beta_1\bar z$. Fixing $\varrho$ with $\varrho^2=\det U$,
choosing $\omega$ with $\omega^2=\det W(1)$, and setting $\nu=\omega\det(L_0R_0)/\varrho$ (which satisfies
$\nu^2=\det V(1)$), \Cref{lem:paired} implies that $V(z)$ and $W(z)$ both have paired spectra if and only if
\begin{equation}\label{eq:FG}
F=\operatorname{Im}\frac{(\alpha_0+\alpha_1 z)^2}{\nu\sqrt z}=0,\qquad
G=\operatorname{Im}\frac{(\beta_0+\beta_1\bar z)^2\sqrt z}{\omega}=0.
\end{equation}
On the unit circle $|z|=1$, the combination $2z^{3/2}(F+iG)$ simplifies to the cubic polynomial
\begin{equation}\label{eq:cubic}
\mathcal P(z)=-i\bigl[z(\alpha_0+\alpha_1 z)^2\bar\nu-(\bar\alpha_0 z+\bar\alpha_1)^2\nu\bigr]
+(\beta_0 z+\beta_1)^2\bar\omega-z(\bar\beta_0+\bar\beta_1 z)^2\omega.
\end{equation}
Hence $\xi\in\mathcal A^\circ$ admits paired spectra if and only if $\mathcal P$ has a root on the unit circle. Define
$N(\xi)\in\{0,1,2,3\}$ to be the number of roots of $\mathcal P$ inside the unit disk $|z|<1$ (counting a vanishing
leading coefficient as a root at infinity). Alternative choices of $L_s,R_s,\omega$, or frame phases merely rotate the
roots by a common phase and rescale $\mathcal P$ by a unit constant, so $N(\xi)$ is well defined and locally constant
away from solutions.

\emph{Orthogonal frame involution.} Consider the involution $\sigma(x,y)=(x^\perp,y^\perp)$ on $\C P^1\times\C P^1$,
which replaces the blocks $(A,B,C,D)$ of $U'$ by $(D,-C,-B,A)$ and therefore preserves $\mathcal A^\circ$. Under
$\sigma$, $(L_0,L_1,R_0,R_1)$ is replaced by $(L_1,-L_0,R_1,-R_0)$, sending $(\alpha_0,\alpha_1,\beta_0,\beta_1)$ to
$(-\bar\alpha_0,-\bar\alpha_1,-\bar\beta_0,-\bar\beta_1)$ and $(\omega,\nu)$ to $(\bar\omega,\bar\nu)$. Substituting
into \Cref{eq:cubic} gives the reciprocal relation
\begin{equation}\label{eq:reciprocal}
\mathcal P_{\sigma(\xi)}(z)=-z^3\,\mathcal P_{\xi}(1/z),
\end{equation}
which inverts every root across the unit circle. Whenever no root lies on the unit circle,
\begin{equation}\label{eq:flip}
N(\sigma(\xi))=3-N(\xi).
\end{equation}

\begin{proof}[Proof of \Cref{thm:sixteen}]
First let $U$ be a generic unitary as in \Cref{lem:generic}. If $\mathcal P$ had no root on the unit circle anywhere on
the connected curve $\mathcal A^\circ$, then $N$ would be constant on $\mathcal A^\circ$, contradicting \Cref{eq:flip}
since $2N=3$ has no integer solution. Thus paired-spectrum frames with $\det A=0$ exist for almost every $U$. For
general $U\in\U(8)$, the tuples $(U,x,y,L_0,L_1,R_0,R_1,Q,S)$ satisfying \Cref{eq:csd}, $\det A=0$, and
\Cref{lem:paired} form a closed subset of a compact space; its projection to $\U(8)$ is therefore compact and dense,
hence all of $\U(8)$. The 16-CNOT circuit follows from \Cref{eq:count} and \Cref{prop:eight}.
\end{proof}

\begin{figure}[t]
\centering
\includegraphics[width=0.7\textwidth]{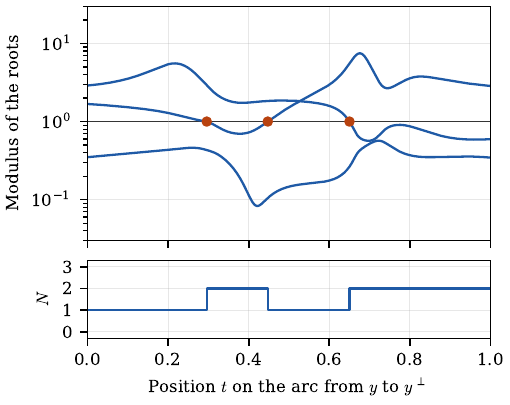}
\caption{Root-counting jump behind \Cref{thm:sixteen} for a Haar-random target. A point $\xi\in\mathcal A$ is tracked
as $y$ traverses the great-circle arc to $y^\perp$. Upper panel: moduli of the three roots of $\mathcal P$. Lower
panel: interior root count $N(\xi)$, jumping from $1$ to $3-1=2$. Each unit-circle crossing yields a 16-CNOT
circuit.}
\label{fig:roots}
\end{figure}

\subsection{One-dimensional search and synthesis algorithm}
\label{sec:algorithm}

The integer invariant $N(\xi)$ converts existence into an explicit one-dimensional bisection (\Cref{fig:roots}).

\begin{proposition}\label{prop:search}
For almost every $U\in\U(8)$, almost every unit vector $y$, and almost every affine coordinate $u$ on $\C P^1$, let
$\xi_1,\dots,\xi_4$ be the four points of $\mathcal A$ above $y$.
\begin{enumerate}
\item If $N(\xi_1)=\dots=N(\xi_4)$, then $N$ jumps along each of the four lifts to $\mathcal A$ of the great-circle
arc $\cos\theta\,y+\sin\theta\,y^\perp$ ($0\le\theta\le\pi/2$).
\item If $N(\xi_i)\neq N(\xi_j)$, then lifting the straight segment from $u(x_i)-u(x_j)$ to $0$ yields two paths on
$\mathcal A$ over a common base point that meet at a branch point; either that branch point is a solution, or $N$
jumps on at least one of the two paths.
\end{enumerate}
Every jump of $N$ yields a point where $\mathcal P$ has a root on the unit circle.
\end{proposition}

The proof of \Cref{prop:search}, which lifts the coordinate difference on the Riemann surface of distinct pairs over
$\C P^1$, is given in \Cref{app:sixteen}.

\begin{algorithm}[t]
\small
\SetKwInOut{KwIn}{Input}
\SetKwInOut{KwOut}{Output}
\SetKwComment{tcp}{$\triangleright$ }{}
\SetCommentSty{textrm}
\SetKwProg{Fn}{}{}{}
\DontPrintSemicolon
\caption{Constructive synthesis of $U$ with at most 16 CNOTs}
\label{alg:sixteen}
\KwIn{$U\in\U(8)$}
\KwOut{a circuit of CNOTs and single-qubit gates equal to $U$ up to global phase}
\If{$U$ has operator Schmidt rank $\le 2$ across some pivot}{
  \Return{the closed-form circuit of \Cref{sec:controlled}}\tcp*{$\le 8$}
}
\For{each pivot in turn, with fresh randomness, at most $60$ times}{
  \For{frames from Newton's method, then from bisection\label{line:methods}}{
    factor $U'$ via \Cref{eq:csd,eq:factored}, with phase $z$ if $\det A=0$\;
    $B_r,B_\ell\leftarrow$ 2-CNOT blocks via \Cref{lem:extract}\;
    $G_0,\dots,G_3\leftarrow$ gates of \Cref{prop:eight} for $\mathcal K$\;
    $\mathcal C\leftarrow$ circuit of \Cref{fig:template}\;
    \lIf{$\mathcal C$ matches $U$\label{line:check}}{\Return{$\mathcal C$}\tcp*[f]{$16$}}
  }
}
\BlankLine
\Fn{Newton's method}{
  solve $F=G=0$ at $z=1$ for $(x,y)$ from random frames\;
}
\BlankLine
\Fn{Bisection}{
  $y\leftarrow$ random unit vector; $\xi_1,\dots,\xi_4\leftarrow$ points of $\mathcal A$ above $y$\;
  \eIf{$N(\xi_1)=\dots=N(\xi_4)$}{
    path $\leftarrow$ lift above the arc from $y$ to $y^\perp$\;
  }{
    path $\leftarrow$ pair with $N(\xi_i)\neq N(\xi_j)$ tracked until merger\;
  }
  $\xi\leftarrow$ jump of $N$ on path, located by bisection\;
  $z\leftarrow$ unit-circle root of $\mathcal P$ at $\xi$\label{line:root}\;
}
\end{algorithm}

\Cref{alg:sixteen} combines this bisection with two faster pathways. First, gates of operator Schmidt rank at most two are detected and synthesized in closed form with at most 8 CNOTs (\Cref{sec:controlled}).
For general targets,
it attempts Newton's method on the four-parameter system $F=G=0$ (at $z=1$) from random invertible frames; this is
fastest on generic targets, while bisection along $\mathcal A$ takes over whenever Newton fails, particularly near
Toffoli and Fredkin. Because $A(x,y)$ is linear in $x$, the four points above $y$ are obtained from a $4{\times}4$
generalized eigenvalue pencil, and branch tracking adapts the step size from the singular-vector slope.

To maintain floating-point accuracy near singular structured gates (where entries of $Q$ or $S$ become as small as the
perturbation $\epsilon$), the algorithm applies a final singular-vector Newton refinement directly on $L_0,R_0,R_1$
and evaluates $F$, $G$, and $\operatorname{Im}\tau$ via three-sine products rather than trace formulas; full numerical
stabilization details are given in \Cref{app:sixteen}. The two-qubit blocks $B_r,B_\ell,G_1,G_2,G_3$ are compiled into
CNOTs and single-qubit gates by the KAK decomposition \cite{vidal2004universal}. In \Cref{line:check}, the synthesized
circuit is multiplied out and accepted if
its maximum entry error after optimal global-phase removal is below $10^{-12}$ (falling back to the best circuit below
$10^{-10}$ if the loop exhausts all attempts).

\subsection{Closed-form shortcut for operator Schmidt rank at most two}
\label{sec:controlled}

Before searching for pivot frames, \Cref{alg:sixteen} checks whether $U$ has operator Schmidt rank at most two across
any single-qubit cut (treating singular values below $10^{-12}$ times the largest as zero). Rank one means $U$ factors
into a single-qubit gate and a two-qubit gate, taking at most 3 CNOTs. Rank two implies, by the theorem of Cohen
and Yu \cite{cohen2013all}, that $U=(u\otimes I_4)\diag(K_0,K_1)(v^\dagger\otimes I_4)$ for single-qubit unitaries
$u,v$ on the pivot, which costs at most 8 CNOTs by \Cref{prop:eight}. Writing $U=a_1\otimes T_1+a_2\otimes T_2$
with linearly independent factors, the span of $a_1,a_2$ contains exactly two rank-one lines up to scale,
$u|0\rangle\langle 0|v^\dagger$ and $u|1\rangle\langle 1|v^\dagger$, given directly by the roots of the quadratic
$\det(a_1+za_2)=0$ (with $a_2$ itself if $\det a_2=0$). Their normalized columns and conjugated rows yield $u$ and $v$.

\begin{figure}[t]
\centering
\input{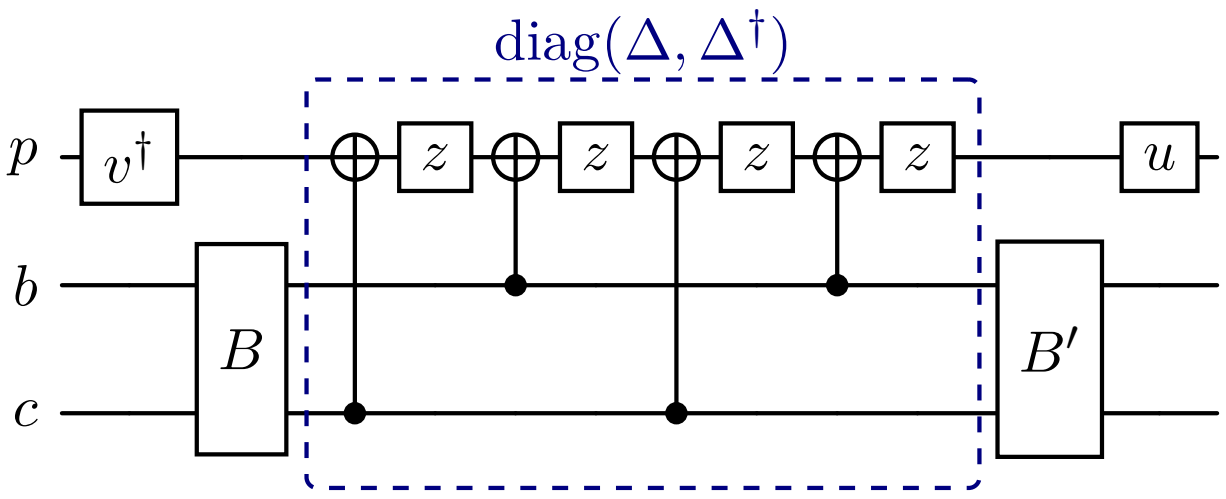}
\caption{Alternative demultiplexed circuit for rank-two unitaries (\Cref{sec:controlled}), from \Cref{eq:demux}. Here
$B=D(t)F$ takes at most 2 CNOTs by \Cref{lem:extract} and $B'=E\,D(-t)$ takes at most 3, reducing the count
below 8 for gates such as Toffoli and CCZ.}
\label{fig:controlled}
\end{figure}

This class encompasses Toffoli, CCZ, Fredkin, diagonal gates, and all singly controlled unitaries. In addition to
\Cref{prop:eight}, \Cref{alg:sixteen} builds the demultiplexed circuit of \Cref{fig:controlled}---implementing
$\diag(\Delta,\Delta^\dagger)$ via a multiplexed rotation of at most 4 CNOTs \cite{shende2006synthesis}---and
returns whichever circuit is shorter. For Toffoli, CCZ, and general diagonal gates, this yields 6 CNOTs, which is
optimal for Toffoli and CCZ \cite{shende2009cnot}.

\section{Universality and classification of 14-CNOT patterns}
\label{sec:fourteen}

We call a chronological sequence of CNOT qubit pairs a \emph{CNOT pattern} and say that it is \emph{universal} if
circuits containing these CNOTs and arbitrary single-qubit gates before, between, and after them implement every
$U\in\U(8)$ up to global phase. Let
\begin{equation}
K=\{u_a\otimes u_b\otimes u_c: u_j\in\SU(2)\},\qquad \mu_d=\{\zeta I_8:\zeta^d=1\}
\end{equation}
denote the local $\SU(2)$ group and the scalar $d$th roots of unity.

\begin{figure}[t]
\centering
\subfloat[Alternating linear pattern $(bc,ab)^7$\label{fig:pattern}]{\input{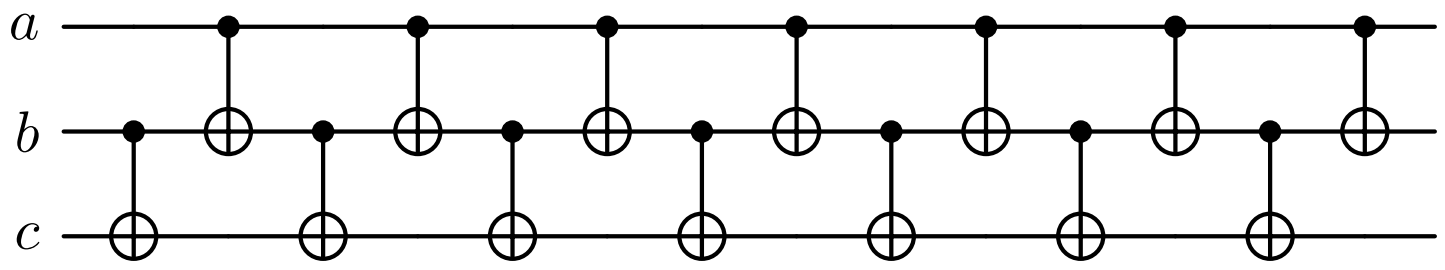}}
\par\medskip
\subfloat[Cyclic pattern $(bc,ab,ac)^4(bc,ab)$\label{fig:cyclic}]{\input{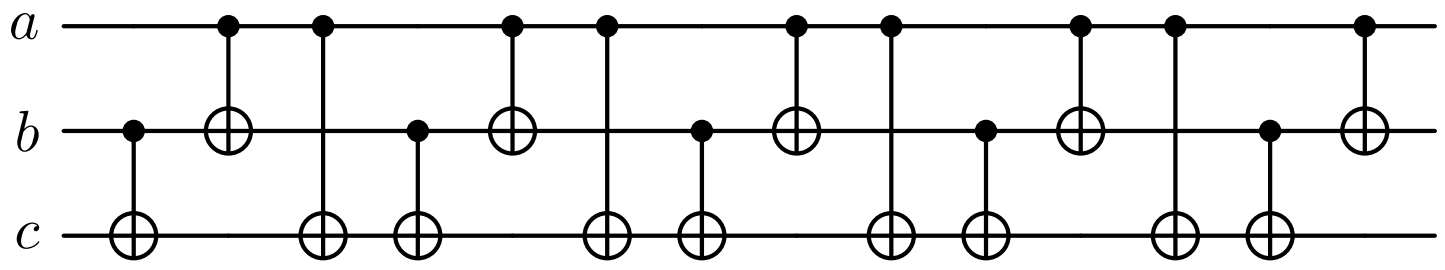}}
\par\medskip
\subfloat[Single-CNOT entangler $C(P,Q)$\label{fig:entangler}]{\input{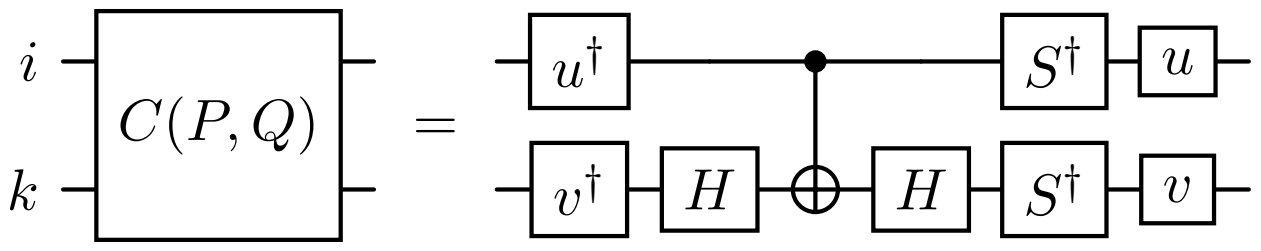}}
\caption{The two 14-CNOT patterns of \Cref{thm:fourteen}~\cite{dong2026exact}, (a)~and~(b), with arbitrary single-qubit gates omitted (CNOT
direction is immaterial up to Hadamards). (c)~Realization of \Cref{eq:entangler} for $P=uZu^\dagger$ and
$Q=vZv^\dagger$, up to global phase, where $S=\diag(1,i)$.}
\label{fig:circuits}
\end{figure}

\begin{theorem}[Dong and Fan \cite{dong2026exact}]\label{thm:fourteen}
The alternating pattern $(bc,ab)^7$ of \Cref{fig:pattern} and the cyclic pattern $(bc,ab,ac)^4(bc,ab)$ of
\Cref{fig:cyclic} are universal, where $ij$ denotes a CNOT between wires $i$ and $j$ and powers denote repetition.
\end{theorem}

\begin{theorem}\label{thm:lists}
Every pattern of 14 CNOTs on three wires in which no two consecutive CNOTs act on the same pair of wires is universal.
\end{theorem}

No 13-CNOT circuit can be universal \cite{shende2004minimal}: any $k$-CNOT circuit factors up to global phase into $k$
four-parameter entanglers (\Cref{eq:entangler}) followed by a nine-parameter local gate, so for $k\le 13$ its image
has dimension at most $4k+9\le 61<\dim\PU(8)=63$ and hence measure zero by Sard's theorem. Thus 14 is the
exact worst-case count. Because neither pattern in \Cref{thm:fourteen} repeats a pair consecutively, \Cref{thm:lists}
strictly subsumes \Cref{thm:fourteen}. Below we first build a 54-dimensional quotient domain and prove
\Cref{thm:fourteen} for the alternating pattern, then generalize the invariant to prove \Cref{thm:lists}, and finally
classify all $3^{14}$ patterns.

\subsection{Quotient manifold and compact circuit domain}
\label{sec:domain}

Because local input gates are free, it suffices to reach every $U\in\SU(8)$ up to right multiplication by $K$ and a
global phase. Let $V_j=\mathrm{span}_\R\{X_j,Y_j,Z_j\}$ be the space of traceless Hermitian operators on wire $j$ with
inner product $\tr(AB)/8$. Conjugation by $U$ transports $(V_a,V_b,V_c)$ to $(UV_aU^\dagger,UV_bU^\dagger,UV_cU^\dagger)$.

\begin{lemma}\label{lem:stabilizer}
The stabilizer in $\SU(8)$ of the ordered triple $(V_a,V_b,V_c)$ under conjugation is $\mu_8K$.
\end{lemma}

\begin{proof}
Conjugation preserves the inner product and the commutator $(A,B)\mapsto [A,B]/(2i)$, hence acts as an $\mathrm{SO}(3)$
rotation on each $V_j$, implemented by some $u_j\in\SU(2)$. Multiplying by $(u_a\otimes u_b\otimes u_c)^\dagger$ leaves
an operator commuting with all local Paulis, which generate all $8{\times}8$ matrices, so it is a scalar in $\mu_8$. The
converse is immediate.
\end{proof}

Retaining one bit of phase, we work on the smooth closed connected 54-manifold
\begin{equation}
\mathcal H=\mu_4K,\qquad \mathcal Q=\SU(8)/\mathcal H,\qquad o=\mathcal H.
\end{equation}
Since $K\cap\mu_8=\{\pm I_8\}$, $\mathcal Q$ is a double cover of $\SU(8)/(\mu_8K)$. Retaining this cover is essential:
any map into $\SU(8)/(\mu_8K)$ that lifts to $\mathcal Q$ has even mod-two degree, causing the invariant below to
vanish. Each coset $g\mathcal H$ determines the transported spaces $V_j(g\mathcal H)=gV_jg^\dagger$, forming smooth
rank-three real vector bundles over $\mathcal Q$.

For distinct wires $i,k$ and unit vectors $P\in V_i$, $Q\in V_k$, the entangler
\begin{equation}\label{eq:entangler}
C(P,Q)=e^{i\pi PQ/4}=(I+iPQ)/\sqrt 2\in\SU(8)
\end{equation}
costs 1 CNOT up to global phase, since conjugating $P,Q$ to $Z_i,Z_k$ relates $C(P,Q)$ to CZ
(\Cref{fig:entangler}).

We build the alternating circuit of \Cref{fig:pattern} in reverse chronological order (step 1 is the output CNOT). Set
$\mathcal X_0=\{*\}$ and $f_0(*)=o$. For $j=1,\dots,14$, take $(i,k)=(a,b)$ for odd $j$ and $(b,c)$ for even $j$. Given
$f_{j-1}:\mathcal X_{j-1}\to\mathcal Q$, over $p\in\mathcal X_{j-1}$ with $q=f_{j-1}(p)$ choose real lines
$\ell\subset V_i(q)$ and $m\subset V_k(q)$, imposing two dimension-matching restrictions: at step~1,
$\ell\subset\mathrm{span}_\R\{X_a,Z_a\}$; at step~2, $m\subset\mathrm{span}_\R\{X_c,Z_c\}$ (noting $V_c(q)=V_c$ after
step~1). Let $\mathcal X_j$ be the resulting total space, and for unit representatives $P\in\ell$, $Q\in m$ and
$q=g\mathcal H$, define
\begin{equation}\label{eq:step}
f_j(p,\ell,m)=e^{i\pi PQ/4}g\mathcal H=g\,C(g^\dagger Pg,g^\dagger Qg)\mathcal H.
\end{equation}

\begin{lemma}\label{lem:domain}
For each $j$, \Cref{eq:step} defines a smooth map $f_j:\mathcal X_j\to\mathcal Q$ on a closed connected manifold. The
final domain $\mathcal X=\mathcal X_{14}$ has dimension 54, and every point in the image of $f=f_{14}$ has a
representative realized up to phase by the circuit of \Cref{fig:pattern}.
\end{lemma}

\begin{proof}
The first form of \Cref{eq:step} is independent of the coset representative $g$. Flipping the sign of one axis changes
the right factor by $e^{-i\pi P'Q'/2}=-iP'Q'\in\mathcal H$ (where $P'=g^\dagger Pg$, $Q'=g^\dagger Qg$, so
$(iP')(iQ')\in K$ and $i\in\mu_4$), while flipping
both leaves it unchanged. Each step forms a tower of two real projective bundles with closed connected fibers of total
dimension $1+2=3$ for $j\in\{1,2\}$ and $2+2=4$ for $j\ge 3$, giving $\dim\mathcal X=6+48=54$. The second expression
in \Cref{eq:step} appends one locally conjugated CNOT on the right at each step, building \Cref{fig:pattern} from
output to input.
\end{proof}

Whereas a full-rank Jacobian at a point proves only local openness, we follow Ref.~\cite{dong2026exact} in computing
the global mod-two degree $\deggg f\in\F_2$, defined by $f^*u_{\mathcal Q}=(\deggg f)\,u_{\mathcal X}$ on top
cohomology generators $u_M\in H^{54}(M;\F_2)$. Whenever $\deggg f=1$, the map $f$ is necessarily surjective.

\subsection{Equivariant degree formula and finite-field evaluation}
\label{sec:degree}

Let $\Gamma=(\Z/2)^d$ act smoothly on a closed connected $n$-manifold $\mathcal Y$ fixing $o\in\mathcal Y$, and let
$\mathcal X$ be a tower of real projectivizations of $\Gamma$-equivariant vector bundles with $\dim\mathcal X=n$ such
that, at every fixed point of each base, the next fiber splits into lines with distinct characters
$\lambda:\Gamma\to\F_2$. A fixed path $p\in\mathcal X^\Gamma$ selects one character line $\lambda$ from the current
character set $A$ at each stage. Treating a basis of characters as polynomial variables, define
\begin{equation}
d(p)=\prod_{\text{selections}}\ \prod_{\mu\in A\setminus\{\lambda\}}(\lambda+\mu),\qquad
e(o)=\prod_{\nu\in T_o\mathcal Y}\nu,
\end{equation}
with tangent characters counted with multiplicity.

\begin{lemma}[Interpolation formula]\label{lem:degree}
Let $f:\mathcal X\to\mathcal Y$ be continuous and $\Gamma$-equivariant. Assign values to the $d$ character basis variables
in a field of characteristic two that are linearly independent over $\F_2$. Evaluated at these values,
\begin{equation}\label{eq:degree}
\deggg f=e(o)\sum_{p\in\mathcal X^\Gamma,\ f(p)=o}\frac{1}{d(p)}.
\end{equation}
\end{lemma}

The finite-dimensional proof of \Cref{lem:degree}, using the mod-two Thom class, the projective bundle theorem
\cite{milnor1974characteristic,bauer2019characteristic}, and Lagrange interpolation, is given in \Cref{app:degree}.
Neither orientability nor transversality at $o$ is required.

\emph{Pauli action and fixed-path transitions.} Identify unsigned three-qubit Pauli strings with
$\mathcal V=\F_2^6$ by encoding $I,X,Z,Y$ on each wire as $0,1,2,3$ in the low, middle, and high two-bit pairs of an
integer in $[0,63]$, with unsigned multiplication given by bitwise XOR ($\oplus$). Let $\Gamma=\mathcal V$ act on
$\mathcal Q$ by left multiplication by the Hermitian Pauli $P_w\in\mathcal H$ (phases lie in $\mu_4$ and act
trivially), fixing $o$. Conjugation of $P_v$ by $P_w$ has character $\chi_v(w)=[v,w]$ (the binary symplectic pairing),
so $\chi_1,\chi_2,\chi_4,\chi_8,\chi_{16},\chi_{32}$ form a character basis, and the action lifts equivariantly to
$\mathcal X$. At $o$, the tangent space $\mathrm{Lie}\,\SU(8)/\mathrm{Lie}\,K$ splits into the 54 character lines of
weight two and three, so $e(o)$ is the product of all 54 nonlocal labels.

At the origin, the three local spaces carry the sorted triples
$S^\circ=((1,2,3),\allowbreak(4,8,12),\allowbreak(16,32,48))$. Along a fixed path, each step selects commuting Pauli axes $x\in A$ and
$y\in B$ from the active wire triples (restricted to the first two labels where a plane constraint applies) and
multiplies the representative on the left by $T_{x,y}=(I+iP_xP_y)/\sqrt 2$. Conjugating the active triples yields,
before sorting,
\begin{equation}\label{eq:transition}
A'=\bigl(v\ \text{if}\ v=x,\ \text{else}\ v\oplus x\oplus y\bigr)_{v\in A},
\end{equation}
and analogously for $B$ with $x$ and $y$ swapped, leaving the spectator triple fixed. Sorting each updated triple
produces the next state $S$. Tracking a single parity bit $\pi\in\F_2$ initialized to $0$ and incremented modulo two
by the inversion parities of the two updated triples before sorting determines which sheet of the double cover
$\mathcal Q$ a returning path hits (proof in \Cref{app:degree}).

\begin{lemma}[Phase test]\label{lem:phase}
A fixed path of length $j$ has endpoint $o$ in $\mathcal Q$ if and only if $S=S^\circ$ and $\pi\equiv j\pmod 2$.
\end{lemma}

\emph{Finite-field recurrence.} We evaluate \Cref{eq:degree} in $\F_{64}=\F_2[t]/(t^6+t+1)$, representing each six-bit
integer $v=\sum_{k=0}^5 v_k2^k$ by $\hat v=\sum_k v_k t^k$ so that the six basis characters take the linearly
independent values $1,t,\dots,t^5$. For an allowed choice $x$ from a set $D$, define
$W(D,x)=\prod_{v\in D\setminus\{x\}}(\hat v+\hat x)^{-1}$. Starting from $F_0(S^\circ,0)=1$, each step $j$ groups all
length-$j$ prefixes by their state $(S,\pi)$ via the dynamic-programming recurrence
\begin{equation}\label{eq:recurrence}
F_j(S',\pi')=\sum_{(S,\pi),\,x,y} F_{j-1}(S,\pi)\,W(D_i,x)\,W(D_k,y),
\end{equation}
summed over all predecessor states $(S,\pi)$ and allowed choices $x\in D_i$, $y\in D_k$ transitioning to $(S',\pi')$
under \Cref{eq:transition}. By \Cref{lem:degree,lem:phase},
\begin{equation}\label{eq:final}
\deggg f=e(o)\,F_{14}(S^\circ,0).
\end{equation}
Whereas direct expansion spans $36\cdot 9^{12}$ paths and an unquotiented symplectic recurrence tracks
$2|\mathrm{Sp}(6,2)|=2{,}903{,}040$ states \cite{dong2026exact}, grouping by unordered triples modulo $K$ caps the
table at $2|\mathrm{Sp}(6,2)|/6^3=13{,}440$ keys, where $6^3$ accounts for axis orderings on the three wires.

\begin{proposition}\label{prop:degree}
For the alternating circuit with the two plane restrictions above, $\deggg f=1$.
\end{proposition}

\begin{proof}
Evaluating \Cref{eq:recurrence} in exact $\F_{64}$ arithmetic (recorded step by step in \Cref{tab:degree} of
\Cref{app:degree}) gives $e(o)=\widehat{17}=1+t^4$ and $F_{14}(S^\circ,0)=\widehat{54}=t+t^2+t^4+t^5$. Hence
\begin{equation}
\deggg f=(1+t^4)(t+t^2+t^4+t^5)\equiv 1\pmod{t^6+t+1}.
\end{equation}
Because the left side of \Cref{eq:final} lies in $\F_2$, its value in $\F_{64}$ determines it uniquely.
\end{proof}

\begin{proof}[Proof of \Cref{thm:fourteen} for the alternating pattern]
If $f$ omitted any point of $\mathcal Q$, the pullback of the point class supported there would vanish, contradicting
\Cref{prop:degree}. Given $U\in\U(8)$, rescale to $\tilde U\in\SU(8)$ and choose a preimage of $\tilde U\mathcal H$
under $f$ with representative $V$. Then $\tilde U=V\zeta h$ for $h\in K$ and $\zeta\in\mu_4$, where $h$ is absorbed as
a local input gate, and \Cref{lem:domain} completes the proof.
\end{proof}

Two observations merit emphasis. First, at step~14 both sheets carry equal sums, $F_{14}(S^\circ,0)=F_{14}(S^\circ,1)
=\widehat{54}$; quotienting by $\mu_8K$ at the outset would add them to zero in characteristic two, confirming why the
double cover $\mathcal Q$ is indispensable. Second, \Cref{app:degree} describes an independent exact verification over
$\F_2[t]/(t^8+t^4+t^3+t^2+1)$ using Gaussian-integer matrix products without the parity rule, confirming $\deggg f=1$
at every one of the 6{,}720 terminal triples on both sheets.

\Cref{thm:fourteen} is nonconstructive: it guarantees exact angles without providing them. For the alternating pattern,
\Cref{app:angles} computes them numerically with a standard damped Gauss--Newton fit of a 65-angle parametrization. A
contraction argument, evaluated in high-precision arithmetic, then certifies that an exact solution lies near the computed
angles, provided that the Jacobian has full rank 63 there and two explicit inequalities hold. This succeeded for all 200
Haar-random targets tested. The certificate is checked one target at a time and is not a constructive proof for every
$U\in\U(8)$: it does not apply where the Jacobian is rank-deficient, as is the case for 18 of the 19 structured targets of
\Cref{tab:special}.

\subsection{Universal non-repeating patterns}
\label{sec:lists}

Removing two dimensions by hand via plane restrictions does not automatically generalize to arbitrary CNOT patterns.
Instead, for any pattern $\mathcal L$ of 14 qubit pairs, we retain the full 56-dimensional tower
$\mathcal X_{\mathcal L}$ (no plane restrictions) with map $f_{\mathcal L}:\mathcal X_{\mathcal L}\to\mathcal Q$. Let
$z_1,\dots,z_{28}\in H^1(\mathcal X_{\mathcal L};\F_2)$ be the first Stiefel--Whitney classes of the 28 tautological
line bundles along the tower, and let $\lambda_m(p)$ denote the character selected at the $m$th choice along a fixed
path $p$.

\begin{lemma}\label{lem:pairing}
For $1\le m\le n\le 28$, under the evaluation of \Cref{lem:degree},
\begin{equation}\label{eq:pairing}
\bigl\langle z_mz_n\,f_{\mathcal L}^*u_{\mathcal Q},[\mathcal X_{\mathcal L}]\bigr\rangle
=e(o)\sum_{f_{\mathcal L}(p)=o}\frac{\lambda_m(p)\lambda_n(p)}{d(p)}.
\end{equation}
If this pairing equals $1$ for at least one pair $(m,n)$, then $\mathcal L$ is universal.
\end{lemma}

\begin{proof}
Because each tautological line bundle is $\Gamma$-equivariant, $z_m$ restricts to $\lambda_m(p)$ on the section of a
fixed path $p$. Repeating the proof of \Cref{lem:degree} with $N>56$ and the degree-56 class $z_mz_n\alpha$ yields
\Cref{eq:pairing}. If $f_{\mathcal L}$ were not surjective, $f_{\mathcal L}^*u_{\mathcal Q}$ would vanish and every
pairing would be zero. Surjectivity implies universality as in the proof of \Cref{thm:fourteen}.
\end{proof}

\begin{proof}[Proof of \Cref{thm:lists}]
There are $3\cdot 2^{13}=24{,}576$ patterns with no two consecutive CNOTs on the same pair. By wire-permutation
symmetry, we fix the first two pairs to $ab$ and $bc$, leaving $4{,}096$ patterns. Using the same 13{,}440-state
$\F_{64}$ recurrence, we split each pattern after step~3: the backward sums over the final eleven steps depend only on
the $3\cdot 2^{10}$ possible eleven-step suffixes and the intermediate state, and are combined with the $9^3$
three-step prefixes to evaluate all 21 pairings $z_mz_n$ with $1\le m\le n\le 6$. All $4{,}096\cdot 21$ evaluations lie
in $\F_2\subset\F_{64}$ (providing a global consistency check), and every pattern attains at least one nonzero pairing.
\end{proof}

Since the cyclic pattern $(bc,ab,ac)^4(bc,ab)$ has no consecutive repetitions, this also completes the proof of
\Cref{thm:fourteen}.

\subsection{Classification of all 14-CNOT patterns}
\label{sec:taxonomy}

Absence of consecutive repetitions is sufficient for universality, but far from necessary. We now classify all
$3^{14}=4{,}782{,}969$ patterns of 14 CNOTs into those proved universal, those proved non-universal, and those
remaining open (\Cref{fig:taxonomy}; \Cref{tab:taxonomy} in \Cref{app:excluded} gives further detail). We encode each
pattern as a word in the alphabet $\{\texttt{x},\texttt{y},\texttt{z}\}$ for the pairs $ab,bc,ac$. Wire permutations and
time reversal preserve universality, partitioning all patterns into $399{,}310$ symmetry classes.

\begin{figure}[t]
\centering
% The classification of all patterns as nested sets, with the counts of scripts/taxonomy.py. Every box is a set and
% contains the boxes inside it. Red: not universal, amber: open, green: universal.
\begin{tikzpicture}[
  font=\footnotesize,
  set/.style={rounded corners=2.5pt,line width=0.5pt},
  no/.style={set,draw=red!65!black,fill=red!65!black!9},
  open/.style={set,draw=orange!80!black,fill=orange!15},
  yes/.style={set,draw=green!45!black,fill=green!45!black!#1},
  unknown/.style={set,draw=black!75,dashed,line width=0.7pt},
  left/.style={anchor=base west,inner sep=0pt},
  right/.style={anchor=base east,inner sep=0pt}]
\def\width{14.8}\def\row{0.66}\def\side{0.24}\def\foot{0.15}
% \nestedset{depth}{style}{name}{size}
\newcommand{\nestedset}[4]{
  \draw[#2] (#1*\side,-#1*\row) rectangle (\width-#1*\side,-8*\row-7*\foot+#1*\foot);
  \node[left] at (#1*\side+0.2,-#1*\row-0.43) {#3};
  \node[right] at (6.3,-#1*\row-0.43) {#4};}
% \difference{depth}{status}{number}{reason}: the patterns of the set outside the next solid box
\newcommand{\difference}[4]{
  \node[left] at (6.95,-#1*\row-0.43) {\textbf{#2}};
  \node[right] at (10.9,-#1*\row-0.43) {#3};
  \node[left] at (11.12,-#1*\row-0.43) {#4};}
\node[left] at (0.2,0.15) {Set};
\node[right] at (6.3,0.15) {Size};
\node[left] at (6.95,0.15) {Of these, outside the next solid box};
\nestedset{0}{no}{All patterns}{$4{,}782{,}969$}
\nestedset{1}{no}{No three in a row}{$1{,}526{,}976$}
\nestedset{2}{open}{Not excluded}{$1{,}504{,}320$}
\nestedset{3}{unknown}{All universal patterns, $\mathcal U$}{unknown}
\nestedset{4}{yes=10}{Proved universal}{$547{,}224$}
\nestedset{5}{yes=17}{At most one repetition}{$184{,}320$}
\nestedset{6}{yes=24}{No two in a row}{$24{,}576$}
\nestedset{7}{yes=32}{Dong and Fan \cite{dong2026exact}}{$12$}
\difference{0}{Not universal}{$3{,}255{,}993$}{\Cref{prop:excluded}(i)}
\difference{1}{Not universal}{$22{,}656$}{\Cref{prop:excluded}(ii), (iii)}
\difference{2}{Open}{$957{,}096$}{no proof either way}
\difference{4}{Universal}{$362{,}904$}{\Cref{eq:pairing}}
\difference{5}{Universal}{$159{,}744$}{\Cref{cor:repetition}}
\difference{6}{Universal}{$24{,}564$}{\Cref{thm:lists}}
\difference{7}{Universal}{$12$}{\Cref{thm:fourteen}}
\end{tikzpicture}
\caption{Classification of all $3^{14}=4{,}782{,}969$ patterns of 14 CNOTs as the nested sets of \Cref{eq:chain}, not to
scale. Each row gives a set and its size, then the status and number of its patterns outside the next solid box, and the
result that decides them. Colors show the same status: not universal (red), open (orange), and universal (green). ``In a
row'' refers to consecutive CNOTs on one pair, two of which form a repetition, ``not excluded'' refers to
\Cref{prop:excluded}, and the 12 patterns of Dong and Fan are the two of \Cref{thm:fourteen} with all wire permutations. The set~$\mathcal U$ of all universal patterns (dashed)
contains every pattern proved universal and none of the excluded ones, but where it divides the open patterns is unknown.}
\label{fig:taxonomy}
\end{figure}

\emph{Proved universal patterns.} We call two consecutive CNOTs on the same pair a \emph{repetition}. Such a pair does
not cancel because arbitrary single-qubit gates intervene, instead generating a 14-parameter subset of $\SU(4)$. Exactly
$1{,}526{,}976$ patterns avoid three consecutive CNOTs on any pair \cite{gomathi2026gradient}. Evaluating
\Cref{eq:pairing} for them across all $\binom{29}{2}=406$ pairings $z_mz_n$ ($1\le m\le n\le 28$) in exact $\F_{64}$
arithmetic---with every output again landing in $\F_2$---proves $522{,}648$ additional patterns universal, for a total of
$547{,}224$. Remarkably, a single repetition never destroys universality, regardless of its position.

\begin{corollary}\label{cor:repetition}
Every pattern of 14 CNOTs with at most one repetition is universal.
\end{corollary}

\begin{proof}
\Cref{thm:lists} covers the $24{,}576$ patterns without a repetition. Exactly one repetition can occur at 13 positions,
each with $3\cdot 2^{12}$ choices of the pairs, which gives $159{,}744$ patterns. None of them has three consecutive CNOTs
on one pair, so all belong to the patterns evaluated above, and each attains at least one nonzero pairing. They are
universal by \Cref{lem:pairing}.
\end{proof}

\Cref{cor:repetition} covers $184{,}320$ patterns and does not extend to all patterns with two repetitions, since
\texttt{xxx} contains two and is excluded below. Of the $405{,}504$ patterns with two repetitions and no \texttt{xxx},
$362{,}904$ are proved universal and $42{,}600$ remain open. For three or more repetitions, all 406 pairings vanish
identically.

\emph{Excluded patterns.} Beyond the trivial triple \texttt{xxx}, additional subwords force a loss of at least three
effective parameters (proved in \Cref{app:excluded}).

\begin{proposition}\label{prop:excluded}
A pattern of 14 CNOTs is not universal if, up to wire permutation and time reversal, it contains any of the following
subwords, where each \textup{\texttt{*}} denotes a single CNOT on a pair distinct from that of its neighbors:
\begin{enumerate}
\item[(i)] \textup{\texttt{xxx}},
\item[(ii)] \textup{\texttt{xx*xx*xx}},
\item[(iii)] \textup{\texttt{xx*xx\,yx\,yy*yy}}, \textup{\texttt{xx*xx\,yz\,xx*xx}}, \textup{\texttt{xx*xx\,yxy\,xx*xx}}, or
\textup{\texttt{xx*xx\,yxz\,xx*xx}}.
\end{enumerate}
\end{proposition}

In case~(i), three consecutive CNOTs collapse into a general two-qubit gate, leaving at most 62 parameters; in
cases~(ii)--(iii), two-qubit rotations commute across intervening single CNOTs between consecutive repetitions,
reducing the parameter rank to at most 62. Together, these conditions rule out $3{,}278{,}649$ patterns:
$3{,}255{,}993$ that contain \texttt{xxx} and $22{,}656$ that do not.

\emph{Open patterns and summary.} For the remaining $957{,}096$ patterns (such as \texttt{xxyyxxyyxxyyxx}), all 406
pairings vanish. Because the products $z_mz_n$ span $H^2(\mathcal X_{\mathcal L};\F_2)$ by the projective bundle
theorem, Poincar\'e duality implies $f_{\mathcal L}^*u_{\mathcal Q}=0$, placing these patterns beyond the mod-two
cohomology test. Nor does parameter counting exclude them: double-precision Jacobian evaluations at random angles
attain full rank 63 for every open class. Overall, the set $\mathcal U$ of all universal 14-CNOT patterns satisfies
\begin{equation}\label{eq:chain}
\begin{aligned}
&\underbrace{\text{Dong and Fan}}_{12}\subsetneq
\underbrace{\text{\Cref{thm:lists}}}_{24{,}576}\subsetneq
\underbrace{\text{\Cref{cor:repetition}}}_{184{,}320}\subsetneq
\underbrace{\text{proved universal}}_{547{,}224}\\
&\quad\subseteq\mathcal U\subseteq\underbrace{\text{not excluded}}_{1{,}504{,}320}\subsetneq
\underbrace{\text{no \texttt{xxx}}}_{1{,}526{,}976}\subsetneq
\underbrace{\text{all patterns}}_{4{,}782{,}969},
\end{aligned}
\end{equation}
where wire permutations turn the two patterns of Dong and Fan into 12. This bounds the universal fraction between
$11.4\%$ and $31.5\%$. On a linear three-qubit chain ($ab$ and $bc$ only,
$2^{14}=16{,}384$ patterns), 138 patterns are proved universal---the two alternating patterns, all 26
single-repetition patterns, and 110 of 132 double-repetition patterns---while 946 remain open.

\section{Benchmarking results}
\label{sec:numerics}

All benchmarks were executed on an Apple M3 Max (one core per target, six in parallel) using Python 3.12, NumPy 2.5,
SciPy 1.17 \cite{virtanen2020scipy}, Qiskit 2.6 \cite{javadi2024quantum}, and mpmath 1.3 \cite{mpmath}. Errors denote the
maximum entry error after optimal global-phase alignment from $\tr(C^\dagger U)$, and runtimes are
wall-clock times per target. Every circuit that \Cref{alg:sixteen} returned in this section has an error below
$10^{-12}$, except for one with $1.8{\times}10^{-12}$ in the stress test of \Cref{sec:stress}.

\subsection{Comparison with search-based numerical synthesis}

As a practical baseline for numerical compilers that search over gate arrangements, we implemented an A*-type search as in
QSearch \cite{davis2020towards} with periodic commitment as in LEAP \cite{smith2023leap}. The search starts from a layer
of single-qubit gates. Expanding a candidate appends a CNOT on each of the three qubit pairs in turn, followed by two new
single-qubit gates, and refits all single-qubit gates by Levenberg--Marquardt from the solution of the parent. The next
candidate to expand minimizes $n+10\sqrt{1-F^2}$, where $n$ is its CNOT count and $F=|\tr(C^\dagger U)|/8$. Once the
closest circuit found so far has at least 5 more CNOTs than at the previous commitment, all other candidates are
discarded. The search stops at the first circuit within Frobenius distance $10^{-10}$ of $U$ up to global phase, and fails
if it finds none with at most 30 CNOTs. CNOTs are then removed one at a time wherever a refit still reaches this
tolerance. The heuristic term is not a lower bound on the remaining CNOT count, so the resulting counts are not guaranteed
to be minimal.

\begin{table}[t]
\caption{Haar-random targets. Routes of \Cref{alg:sixteen} are Newton's method (N) and bisection (B), with target
counts in parentheses. Search-based synthesis was evaluated on the first 200 targets.}
\label{tab:haar}
\begin{ruledtabular}
\begin{tabular}{lcc}
 & \Cref{alg:sixteen} & Search-based \\
\colrule
Targets & 2{,}000 & 200 \\
CNOTs & 16 for all & 14 for all \\
Routes & N (1{,}874), B (126) & -- \\
Largest entry error & $1.6{\times}10^{-14}$ & $3.0{\times}10^{-14}$ \\
Median time (s) & 0.019 & 1.2 \\
\end{tabular}
\end{ruledtabular}

\end{table}

\begin{figure}[t]
\centering
\includegraphics[width=0.7\textwidth]{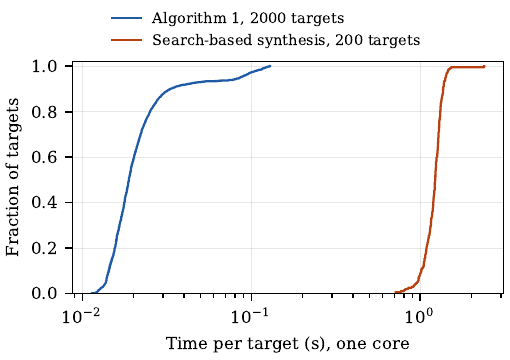}
\caption{Runtime distributions per Haar-random target for \Cref{alg:sixteen} and search-based synthesis.}
\label{fig:runtime}
\end{figure}

\begin{table}[t]
\caption{Structured targets. Route C is the closed-form path of \Cref{sec:controlled}; N is Newton's method. The
Margolus gate equals Toffoli up to relative phases.}
\label{tab:special}
\begin{ruledtabular}
\begin{tabular}{lccccc}
 & \multicolumn{3}{c}{\Cref{alg:sixteen}} & \multicolumn{2}{c}{Search-based} \\
\cmidrule(lr){2-4}\cmidrule(lr){5-6}
Target & CNOTs & Route & Time (s) & CNOTs & Time (s) \\
\colrule
Identity & 0 & C & 0.001 & 0 & 0.001 \\
Toffoli & 6 & C & 0.011 & 6 & 0.48 \\
CCZ & 6 & C & 0.011 & 7 & 0.22 \\
Fredkin & 8 & C & 0.005 & 8 & 0.29 \\
Margolus & 8 & C & 0.008 & 4 & 0.082 \\
$\mathrm{SWAP}_{a,c}$ & 3 & C & 0.001 & 3 & 0.030 \\
Cyclic shift & 16 & N & 0.006 & 6 & 0.30 \\
QFT & 16 & N & 0.006 & 6 & 0.15 \\
Random $\U(2)^{\otimes 3}$ & 0 & C & 0.001 & 0 & 0.001 \\
Random $\U(4)_{a,b}$ & 3 & C & 0.001 & 3 & 0.035 \\
Random $\U(4)_{a,c}$ & 3 & C & 0.001 & 3 & 0.038 \\
Random $\diag(\U(4),\U(4))$ & 8 & C & 0.005 & 8 & 0.17 \\
$\U(2)^{\otimes 3}\cdot\mathrm{CCX}\cdot\U(2)^{\otimes 3}$ & 8 & C & 0.011 & 6 & 0.34 \\
$\U(4)_{b,c}\cdot\mathrm{CCX}_{a,b,c}$ & 8 & C & 0.005 & 8 & 0.19 \\
Random diagonal & 6 & C & 0.010 & 8 & 0.22 \\
Random $\mathrm{SO}(8)$ & 16 & N & 0.026 & 10 & 0.39 \\
Random permutation 1 & 16 & N & 0.037 & 9 & 0.49 \\
Random permutation 2 & 16 & N & 0.006 & 7 & 0.16 \\
Random permutation 3 & 16 & N & 0.11 & 7 & 0.20 \\
\end{tabular}
\end{ruledtabular}

\end{table}

\begin{table}[t]
\caption{Perturbed targets $e^{i\epsilon\Theta}G$ for random unit-norm Hermitian $\Theta$ (200 draws per row for
\Cref{alg:sixteen}; first 20 draws for search-based synthesis). ``Found'' reports successful search-based runs, over
which its remaining columns are aggregated. Routes follow \Cref{tab:haar,tab:special}; times are medians.}
\label{tab:near}
\begin{ruledtabular}
\begin{tabular}{lccccccc}
 & & \multicolumn{3}{c}{\Cref{alg:sixteen}} & \multicolumn{3}{c}{Search-based} \\
\cmidrule(lr){3-5}\cmidrule(lr){6-8}
$G$ & $\epsilon$ & CNOTs & Routes & Time (s) & CNOTs & Found & Time (s) \\
\colrule
Identity & $10^{-2}$ & 16 & N (195), B (5) & 0.017 & 14--16 & 16/20 & 8.1 \\
 & $10^{-3}$ & 16 & N (198), B (2) & 0.016 & 14--26 & 16/20 & 15 \\
 & $10^{-5}$ & 16 & N (197), B (3) & 0.016 & 17--27 & 10/20 & 18 \\
 & $10^{-7}$ & 16 & N (197), B (3) & 0.015 & 18--25 & 11/20 & 17 \\
 & $10^{-9}$ & 16 & N (196), B (4) & 0.014 & 18--25 & 9/20 & 22 \\
 & $10^{-12}$ & 0--2 & C & 0.001 & 0 & 20/20 & 0.006 \\
\colrule
Toffoli & $10^{-2}$ & 16 & N (91), B (109) & 0.062 & 14 & 20/20 & 4.3 \\
 & $10^{-3}$ & 16 & N (88), B (112) & 0.062 & 14 & 20/20 & 6.3 \\
 & $10^{-5}$ & 16 & N (39), B (161) & 0.064 & 14--16 & 20/20 & 12 \\
 & $10^{-7}$ & 16 & B & 0.065 & 15 & 20/20 & 13 \\
 & $10^{-9}$ & 16 & B & 0.067 & 15--16 & 20/20 & 21 \\
 & $10^{-12}$ & 8 & C & 0.012 & 6--7 & 20/20 & 0.38 \\
\colrule
Fredkin & $10^{-2}$ & 16 & N (92), B (108) & 0.061 & 14 & 20/20 & 4.7 \\
 & $10^{-3}$ & 16 & N (88), B (112) & 0.062 & 14--15 & 20/20 & 6.8 \\
 & $10^{-5}$ & 16 & N (32), B (168) & 0.064 & 15--18 & 20/20 & 11 \\
 & $10^{-7}$ & 16 & B & 0.066 & 15--17 & 20/20 & 9.7 \\
 & $10^{-9}$ & 16 & B & 0.067 & 15--18 & 20/20 & 14 \\
 & $10^{-12}$ & 8 & C & 0.005 & 7--8 & 20/20 & 0.32 \\
\end{tabular}
\end{ruledtabular}

\end{table}

\emph{Haar-random targets} (\Cref{tab:haar}, \Cref{fig:runtime}). \Cref{alg:sixteen} synthesized all 2{,}000 targets
with 16 CNOTs, with bisection resolving the 126 cases where Newton's method failed. Search-based synthesis reached 14
CNOTs on all 200 targets tested, but its median runtime was about 65 times longer.

\emph{Structured targets} (\Cref{tab:special}). Across 19 standard and subgroup unitaries, \Cref{alg:sixteen}
synthesized every rank-$\le 2$ gate in closed form with at most 8 CNOTs---including 6 for Toffoli, CCZ, and a
random diagonal gate---while defaulting to 16 CNOTs on higher-rank gates (cyclic shift, QFT, random $\mathrm{SO}(8)$,
and random permutations). Search-based synthesis discovered shorter circuits (6--10 CNOTs) on those six high-rank
targets as well as on Margolus and locally dressed Toffoli, but used more CNOTs on CCZ and the diagonal gate and took
longer on every target that needs a CNOT.

\emph{Targets near structured gates} (\Cref{tab:near}). For perturbations $\epsilon\in[10^{-9},10^{-2}]$ around the
identity, Toffoli, and Fredkin, \Cref{alg:sixteen} synthesized all 3{,}000 targets with 16 CNOTs.
Consistent with \Cref{prop:obstruction}, Newton's method failed increasingly often as $\epsilon\to 0$ near Toffoli and
Fredkin, with bisection taking over completely at $\epsilon\le 10^{-7}$; at $\epsilon=10^{-12}$, all 600 targets
entered the rank-two branch and took at most 8 CNOTs with error $\sim\epsilon$. In contrast, search-based synthesis
took roughly 70 to 300 times longer near Toffoli and Fredkin (14--18 CNOTs) and struggled severely near the identity, finding
circuits for only 62 of 100 targets (41 exceeding 16 CNOTs), plausibly because a circuit without CNOTs already
lies within about $\epsilon$ of the target, so that the heuristic term is of order $\epsilon$ from the start and hardly
distinguishes the candidates. (If an approximation error of
order $\epsilon$ is acceptable, relaxing the tolerance trivially recovers the short circuit for $G$.)

\subsection{Comparison with 17-CNOT constructive synthesis}

\begin{table}[t]
\caption{CNOT counts and median runtimes for \Cref{alg:sixteen} versus Qcircuits \cite{tahir2026qcircuits} (using its
non-fitting 17-CNOT mode, and its 8-CNOT mode on 200 Haar-random block-diagonal gates $\diag(\U(4),\U(4))$). Each
structured gate was run once. Perturbed rows aggregate $\epsilon\in[10^{-9},10^{-2}]$ as in \Cref{tab:near}.}
\label{tab:compare}
\begin{ruledtabular}
\begin{tabular}{lcccc}
 & \multicolumn{2}{c}{\Cref{alg:sixteen}} & \multicolumn{2}{c}{Qcircuits} \\
\cmidrule(lr){2-3}\cmidrule(lr){4-5}
Targets & CNOTs & Time (s) & CNOTs & Time (s) \\
\colrule
Haar random & 16 & 0.019 & 17 & 0.011 \\
$\diag(\U(4),\U(4))$ & 8 & 0.005 & 8 & 0.009 \\
\colrule
\multicolumn{5}{l}{Structured gates of \Cref{tab:special}} \\
\quad Toffoli & 6 & 0.011 & 17 & 0.010 \\
\quad CCZ & 6 & 0.011 & 17 & 0.009 \\
\quad Fredkin & 8 & 0.005 & 17 & 0.009 \\
\quad Margolus & 8 & 0.008 & 17 & 0.009 \\
\quad $\mathrm{SWAP}_{a,c}$ & 3 & 0.001 & 17 & 0.009 \\
\quad Random $\U(4)_{a,b}$ & 3 & 0.001 & 17 & 0.011 \\
\quad Random diagonal & 6 & 0.010 & 17 & 0.010 \\
\quad QFT & 16 & 0.006 & 17 & 0.009 \\
\quad Cyclic shift & 16 & 0.006 & 17 & 0.010 \\
\quad Random $\mathrm{SO}(8)$ & 16 & 0.026 & 17 & 0.029 \\
\quad Random permutations 1--3 & 16 & 0.037 & 17 & 0.011 \\
\colrule
\multicolumn{5}{l}{At a distance $\epsilon$ of $10^{-2}$ to $10^{-9}$ from} \\
\quad the identity & 16 & 0.016 & 17 & 0.010 \\
\quad Toffoli & 16 & 0.065 & 17 & 0.011 \\
\quad Fredkin & 16 & 0.065 & 17 & 0.011 \\
\end{tabular}
\end{ruledtabular}

\end{table}

We benchmarked Qcircuits \cite{tahir2026qcircuits} in its exact, non-fitting 17-CNOT mode across all 5{,}619
targets of \Cref{tab:haar,tab:special,tab:near} (\Cref{tab:compare}). Qcircuits succeeded on every target with
17 CNOTs (across all three qubit pairs, as in our template) and entry errors below $2{\times}10^{-13}$.
\Cref{alg:sixteen} uses at most 16 CNOTs on every target and only 0--8 on the structured gates of operator Schmidt rank
at most two, for example 6 for Toffoli. Qiskit's highest-level transpiler removed at most 1 CNOT from Qcircuits'
fixed-template outputs on the structured gates. The runtime of \Cref{alg:sixteen} remains within a factor of two on
Haar-random targets (and is about six times longer near Toffoli and Fredkin, where bisection dominates). On 200 random
block-diagonal gates $\diag(\U(4),\U(4))$, both methods use 8 CNOTs in closed form, with comparable runtimes.

\subsection{Stress tests and bisection validation}
\label{sec:stress}

To isolate \Cref{thm:sixteen} and \Cref{prop:search} from Newton's method and restarts, we ran a single-shot bisection
across all three pivots on 1{,}000 Haar-random targets and 100 perturbed targets for each gate and $\epsilon\in
[10^{-9},10^{-2}]$ of \Cref{tab:near} (7{,}500 trials in total). The flip relation $N(\sigma(\xi))=3-N(\xi)$ held at
all four starting points in every trial, and single-shot bisection achieved error below $10^{-10}$ in 7{,}493 cases
(100\% on random targets), with the seven failures occurring solely at $\epsilon=10^{-9}$ near the identity or Fredkin
due to rounding noise.

Finally, as an adversarial stress test, we generated 10{,}000 random products of up to four structured gates (CNOT,
SWAP, Toffoli, Fredkin, diagonal, two-qubit, and Pauli rotations) interleaved with arbitrary local layers and
perturbed by log-uniform distances $\epsilon\in[10^{-14.5},10^{-0.5}]$ (or $\epsilon=0$). \Cref{alg:sixteen} returned
at most 16 CNOTs on all 10{,}000 targets, all but four of them within half a second and the slowest in about 4 seconds.

\section{Discussion}

This work advances exact three-qubit unitary synthesis on two fronts. On the constructive side, lowering the worst-case
bound from 17 to 16 CNOTs does not rely on high-dimensional parameter fitting: restricting the pivot frames
to the singular-block curve turns the paired-spectrum conditions into a single cubic root-counting invariant whose
parity jump is guaranteed globally. That same restriction resolves the obstruction on invertible blocks near Toffoli
and Fredkin (\Cref{prop:obstruction}), while the block-diagonal core is synthesized in closed form
(\Cref{prop:eight}). On the optimal-count side, dividing out local
input gates shrinks the mod-two degree recurrence by a factor of $6^3$, transforming 14-CNOT universality from an
isolated check on two patterns into broad structural results (\Cref{thm:lists,cor:repetition}) and a classification
covering four fifths of all $3^{14}$ patterns.

In compilation practice, constructive synthesis and numerical optimization play complementary roles. Search-based
synthesis achieves the optimal 14 CNOTs on generic unitaries and discovers markedly shorter circuits on
high-rank structured gates such as QFT or permutations, whereas fixed-pattern optimization (\Cref{app:angles}) reaches
14 CNOTs rapidly on random targets with certifiable exactness. Both, however, face severe runtime or
convergence penalties near the identity and singular structured gates, where \Cref{alg:sixteen} still returned at most
16 CNOTs, typically within a fraction of a second. Moreover, our classification (\Cref{sec:taxonomy}) supplies compilers with
$547{,}224$ certified universal 14-CNOT patterns---including 138 linear nearest-neighbor patterns---allowing
numerical synthesis to select a pattern compatible with hardware connectivity or adjacent circuit blocks.

Three concrete open problems define the boundaries of the present results. First, can constructive synthesis be pushed
to 15 or 14 CNOTs? The paired-spectrum equations leave two real frame parameters free; imposing a third
spectral condition saves 1 CNOT in $\mathcal K$ (\Cref{app:fifteen}) and succeeded empirically on all 15{,}619
benchmark targets, yet a global existence proof remains open because the integer invariant $N$ tracks only the first
two conditions. Second, while \Cref{alg:sixteen} is proved to succeed for almost every unitary in exact arithmetic
(\Cref{prop:search}) and succeeded across all 15{,}619 floating-point tests, deriving rigorous backward error bounds
near high-codimension strata remains open. Third, $957{,}096$ 14-CNOT patterns remain unclassified: all possess
full-rank generic Jacobians yet vanish under every mod-two degree pairing ($f_{\mathcal L}^*u_{\mathcal Q}=0$),
indicating that deciding their universality will require invariants beyond $\F_2$ cohomology.

\iffalse
\section*{Acknowledgments}
AI tools were used in this work. The proof of \Cref{thm:fourteen} given here for the alternating pattern and the programs
that check it were first drafted with ChatGPT (OpenAI). \Cref{thm:sixteen},
\Cref{prop:eight,prop:search,prop:excluded,prop:obstruction}, \Cref{alg:sixteen}, \Cref{thm:lists}, \Cref{cor:repetition}, the certificate of
\Cref{app:angles}, the variant of \Cref{app:fifteen}, the other programs, and the text were developed with Claude
(Anthropic). Antigravity (Google) was used to review the manuscript and to edit its language.
\fi

\bibliographystyle{quantum}
\bibliography{references}

\appendix
\crefalias{section}{appendix}

\section{Technical proofs and numerical stabilization for 16-CNOT synthesis}
\label{app:sixteen}

This appendix provides the deferred proofs of \Cref{lem:generic} and \Cref{prop:search}, establishes the
invertible-block obstruction near Toffoli and Fredkin, and summarizes the numerical stabilization used in
\Cref{alg:sixteen}.

\subsection{Generic properties of the singular-block curve}

\begin{proof}[Proof of \Cref{lem:generic}]
Write $U_{ij}$ for the $4{\times}4$ blocks of $U$, so $A=A(x,y)=\sum_{i,j}y_iU_{ij}x_j$. For smoothness and rank, let
$U$ range over $\C^{8\times 8}$; the exceptional set is algebraic, and a polynomial vanishing on a positive-measure
subset of $\U(8)$ vanishes identically, so it suffices to show the exceptional set is proper. Triples $(U,x,y)$ have
complex dimension $64+2$. Pick $x',y'$ linearly independent of $x,y$; as $U$ varies, $A(x,y)$, $A(x',y)$, and
$A(x,y')$ vary independently. Rank at most two imposes four complex equations (leaving dimension 62). When
$\operatorname{rank}A=3$ with left and right kernel vectors $k_\ell,k_r$, the partial derivatives of $\det A$ along
$x$ and $y$ are nonzero multiples of $k_\ell^\dagger A(x',y)k_r$ and $k_\ell^\dagger A(x,y')k_r$, so a singular point
of $\mathcal A$ imposes three independent equations (leaving dimension 63). Both dimensions lie below 64, proving
generic smoothness and rank three. If $\mathcal A$ were disconnected, it would split into disjoint curves of nonzero
bidegrees $(m,n)$ and $(4-m,4-n)$ in $\C P^1\times\C P^1$, which is impossible since their intersection number
$m(4-n)+n(4-m)$ is strictly positive.

Because $B$ depends anti-holomorphically on $x$ via $x^\perp$, we count real dimensions for $\mathcal A\cap\mathcal B$.
Triples $(U,x,y)\in\U(8)\times\C P^1\times\C P^1$ have real dimension $64+4$, and by the first part $B$ has rank three
on $\mathcal B$ generically. At a point of $\mathcal A\cap\mathcal B$, let $m_\ell,m_r$ span the left and right
kernels of $B$. Right-multiplying $U'$ by $I+X$ for a small anti-Hermitian $X$ with lower-left block $Y$ perturbs
$\det A$ and $\det B$ to first order by nonzero multiples of
\begin{equation}
(B^\dagger k_\ell)^\dagger Yk_r\quad\text{and}\quad\overline{m_r^\dagger Y(A^\dagger m_\ell)}.
\end{equation}
Since $AA^\dagger+BB^\dagger=I$, both $B^\dagger k_\ell$ and $A^\dagger m_\ell$ are nonzero, and $Bm_r=0$ implies
$B^\dagger k_\ell\perp m_r$. Thus $Y$ can assign both complex variations independently, so $\det A=\det B=0$ cuts out
a real 64-manifold. By Sard's theorem, almost every $U\in\U(8)$ is a regular value of its projection, making the
compact fiber $\mathcal A\cap\mathcal B$ discrete and hence finite.
\end{proof}

\subsection{Convergence of the one-dimensional path search}

\begin{proof}[Proof of \Cref{prop:search}]
Because $N$ is locally constant away from solutions, any jump locates a unit-circle root of $\mathcal P$. A generic
path avoids both the finite set $\mathcal A\cap\mathcal B$ and the branch points of the projection
$\mathcal A\to\C P^1$, $(x,y)\mapsto y$. In case~1, the four lifts above the great-circle arc from $y$ to $y^\perp$
are therefore smooth, starting with value $N(\xi_1)$ and ending at $\sigma(\xi_i)$ with value $3-N(\xi_1)\neq N(\xi_1)$
by \Cref{eq:flip}, forcing a jump on each path.

In case~2, distinct pairs $(\xi,\xi')$ on $\mathcal A$ above the same $y$ form a finite unbranched covering of
$\C P^1$ away from branch values, whose compactification is a compact Riemann surface. The affine coordinate difference
$\delta=u(x)-u(x')$ is meromorphic on this surface and nonconstant on the connected component of $(\xi_i,\xi_j)$:
projecting to the first component maps onto the connected curve $\mathcal A$, so where $u(x)=\infty$ the second point
has finite coordinate and $\delta$ has a pole. For almost every $y$, the straight segment from $\delta(\xi_i,\xi_j)$
to $0$ avoids nonzero critical values of $\delta$ and thus lifts to a pair of paths merging at a zero of $\delta$,
which is a branch point of $\mathcal A\to\C P^1$. For almost every $U$, no branch point lies in $\mathcal B$:
$\mathcal A\cap\mathcal B$ has real codimension four in the $(64+4)$-dimensional space of $(U,x,y)$, and a branch
point adds the complex equation $k_\ell^\dagger Bk_r=0$ (since varying $x$ toward $x^\perp$ shifts $A$ along $B$),
which is independent of $\det A=\det B=0$ under right multiplication of $U'$ by $\diag(I_4,u)$, $u\in\U(4)$. This
leaves real dimension $62<64$. If the merger point is not itself a solution, $N$ is constant in a neighborhood of it,
so the two values of $N$ must agree near the endpoint despite differing at the start, forcing at least one jump.
\end{proof}

\subsection{Obstruction on invertible blocks near Toffoli}
\label{app:obstruction}

\begin{proposition}\label{prop:obstruction}
Let $U=(u\otimes I_4)\diag(K_0,K_1)(v^\dagger\otimes I_4)$ where $K_0K_1^\dagger$ has eigenvalues $\{g,g,g,-g\}$, with
$p$ as pivot. Then no pivot frames with both $A$ and $B$ invertible yield paired spectra for both $V$ and $W$. This
applies to Toffoli and CCZ for any pivot, and to Fredkin with its control as pivot.
\end{proposition}

\begin{proof}
Write $\Pol(M)=M(M^\dagger M)^{-1/2}$ for the unitary polar factor of a nonsingular matrix $M$. When $A$ and $B$ are
invertible, so is $C$, and \Cref{eq:csd} yields $V=i\Pol(A)\Pol(C)^\dagger$ and $W=-i\Pol(A)^\dagger\Pol(B)$. Allowing
$f_x,f_y\in\U(2)$ absorbs $u$ and $v$. Right-multiplying $U$ by $I_2\otimes K_1^\dagger$, conjugating by $I_2\otimes E$
to diagonalize $K_0K_1^\dagger$, and absorbing $g$ into $\diag(g,1)$ on $p$ reduces $U$ to $\diag(G,I_4)$ with
$G=\diag(1,1,1,-1)$ without changing the spectra of $V$ and $W$. Setting $\Omega=f_yf_x\in\U(2)$ and
$\mathcal N=f_x^\dagger Zf_x=\bm n\cdot\bm\sigma$ ($|\bm n|=1$), the blocks of $U'$ are diagonal, with
$\begin{psmallmatrix}A_{kk}&B_{kk}\\C_{kk}&D_{kk}\end{psmallmatrix}$ equal to $\Omega$ for $k\le 3$ and
$-\Omega\mathcal N$ for $k=4$. Dropping the canceling sign, $V$ and $W$ are diagonal with three equal entries, so
paired spectra force both to be scalar. With $e_0=(1,0)^{\mathsf T}$, $V$ is scalar iff $\Omega e_0$ and
$\Omega\mathcal N e_0$ share the same Bloch longitude, and $W$ is scalar iff $\Omega^\dagger e_0$ and
$\mathcal N\Omega^\dagger e_0$ share the same longitude; invertibility of $A,B$ keeps all four points off the poles.

Let $R\in\mathrm{SO}(3)$ be the Bloch rotation of $\Omega$, $\hat z$ the north pole, and
$\hat q=R^{-1}\hat z\neq\pm\hat z$, while $\mathcal N$ acts as the half-turn $R_{\bm n}$. The $W$ condition requires
$\hat q$ and $R_{\bm n}\hat q=2(\bm n\cdot\hat q)\bm n-\hat q$ to lie in the same open half-plane bounded by the $z$
axis, forcing $\bm n$ into the plane $\Sigma=\mathrm{span}_\R\{\hat z,\hat q\}$ (since $\bm n\cdot\hat q=0$ sends
$\hat q$ to $-\hat q$). The $V$ condition requires $R\hat z$ and $RR_{\bm n}\hat z$ to share an open half-plane
bounded by $\hat z$; applying $R^{-1}$ places $R_{\bm n}\hat z$ in the open half-plane of $\Sigma$ bounded by $\hat q$
and containing $\hat z$. Measuring angles in $\Sigma$ from $\hat z$ with $\hat q$ at $\theta\in(0,\pi)$ and $\bm n$ at
$\alpha$, the reflection $R_{\bm n}$ sends $\beta\mapsto 2\alpha-\beta$. The two conditions read
$2\alpha-\theta\in(0,\pi)$ and $2\alpha\in(\theta-\pi,\theta)$ modulo $2\pi$, which are mutually contradictory. For
Toffoli, CCZ, and Fredkin (control pivot), $K_0K_1^\dagger$ is locally equivalent to CNOT, CZ, or SWAP, all having
eigenvalues $\{g,g,g,-g\}$.
\end{proof}

\subsection{Numerical stabilization near singular blocks}

Near a structured gate $G$ at distance $\epsilon$, up to three diagonal entries of $Q$ or $S$ can be $O(\epsilon)$,
causing $V$ and $W$ to vary on a scale of $\epsilon$ (or faster) in the frames where double-precision control of $y$
becomes insufficient. \Cref{alg:sixteen} stabilizes this regime in three ways. First, in a final polishing step, $L_1$
is held fixed while Newton's method directly refines the singular vectors in $L_0,R_0,R_1$ via unitary rotations
mixing subspaces with near-zero $Q$ or $S$ entries; such rotations perturb $U'$ only proportionally to those small
entries, and the minimum-norm perturbation to $U'$ is selected. Second, if bisection crosses a point where $B$ is
also numerically singular, the corresponding singular vectors rotate freely and bisection interpolates directly
between the decompositions on the two sides. Third, to preserve relative precision when multiple factors are small,
$F$, $G$, and $\operatorname{Im}\tau$ are evaluated as products of three sines rather than via trace formulas: using
sums of pairs of eigenphases for $F$ and $G$, and $\operatorname{Im}\tau=4\sin 2\alpha\sin 2\beta\sin 2\gamma$ in
the Weyl coordinates $(\alpha,\beta,\gamma)$ of a two-qubit gate.

\section{Topological degree proofs and independent verification}
\label{app:degree}

This appendix supplies the proofs of \Cref{lem:degree,lem:phase}, tabulates the finite-field recurrence behind
\Cref{prop:degree}, and describes an independent exact matrix verification.

\subsection{Proof of the interpolation formula}

\begin{proof}[Proof of \Cref{lem:degree}]
Fix $N>n$, let $E=(S^N)^d$ carry independent antipodal actions by the generators dual to the chosen character basis,
and set $B=E/\Gamma=(\R P^N)^d$. Writing $\mathcal Z_B=E\times_\Gamma\mathcal Z$, we have
$H^*(B;\F_2)=\F_2[t_1,\dots,t_d]/(t_1^{N+1},\dots,t_d^{N+1})$, so classes of degree at most $n$ admit unique
homogeneous polynomial representatives. Each character line induces a tensor product of tautological line bundles on
$B$ whose first Stiefel--Whitney class is the corresponding linear form.

The fixed point $o\in\mathcal Y$ defines a constant section of $\mathcal Y_B\to B$. Let $\tau\in H^n(\mathcal Y_B;\F_2)$
be the image of its mod-two Thom class (defined relative to the complement of the section). It restricts to the point
class on each fiber, to the top Stiefel--Whitney class $e(o)$ of the normal bundle $E\times_\Gamma T_o\mathcal Y$ along
the section $o$, and to zero along every other fixed-point section. Hence $\alpha=f_B^*\tau$ restricts on a fixed-path
section $p$ to $e(o)$ if $f(p)=o$ and to $0$ otherwise.

At each projective-bundle stage $\pi:P(V)\to D$ of rank $r$ in the tower $\mathcal X_B$, let $z=w_1(\ell)$ for the
tautological line bundle $\ell$. By the Leray--Hirsch theorem, every class $\eta$ expands uniquely as
$\eta=\sum_{i=0}^{r-1}\pi^*\eta_i\,z^i$. Extracting the top coefficient $\eta_{r-1}$ commutes with restriction to a
fiber over $B$, where the product of successive highest powers generates $H^n(\mathcal X;\F_2)$; iterating from the
top of the tower down to the base therefore extracts the scalar $\deggg f$ from $\alpha$.

For a fixed-path section $s:B\to D$ and its extension $s_\lambda$ selecting the character line $\lambda\in A$, we have
$s_\lambda^*z=\lambda$, hence $s_\lambda^*\eta=\sum_i(s^*\eta_i)\lambda^i$. Evaluating polynomial representatives at
linearly independent elements of a characteristic-two field makes the nodes $\lambda\in A$ distinct, so Lagrange
interpolation gives
\begin{equation}
s^*\eta_{r-1}=\sum_{\lambda\in A}\frac{s_\lambda^*\eta}{\prod_{\mu\in A\setminus\{\lambda\}}(\lambda+\mu)}.
\end{equation}
Because we start at degree $n<N$ and each extraction lowers the degree by $r-1$, every polynomial identity holds
without truncation modulo $(t_k^{N+1})$. Iterating down the tower and inserting the restrictions of $\alpha$ yields
\Cref{eq:degree}.
\end{proof}

\subsection{Proof of the phase test}

\begin{proof}[Proof of \Cref{lem:phase}]
Returning to $o$ requires $S=S^\circ$. Assuming $S=S^\circ$, let $g$ be the product of the $j$ transition factors
$T_{x,y}$ along the path. By \Cref{lem:stabilizer}, $g\in\mu_8K$. On each local Pauli triple, conjugation by $g$
induces a signed permutation of determinant one whose unsigned parity sums across the three wires to $\pi$. Every such
signed permutation on a single wire is generated by quarter turns $(I+iP)/\sqrt 2$ ($P\in\{X,Y,Z\}$), each inducing a
transposition of two unsigned axes, while squares of quarter turns flip any pair of signs. Thus there exists a product
$h\in K$ of $m$ quarter turns with $m\equiv\pi\pmod 2$ inducing the same signed action as $g$. Consequently
$gh^{-1}=\zeta I_8$ for some $\zeta\in\mu_8$. Since $2^{j/2}g$ and $2^{m/2}h$ have entries in $\Z[i]$, dividing at a
nonzero entry yields $2^{(j-m)/2}\zeta\in\mathbb{Q}(i)$. Among eighth roots of unity, $\mu_4\subset\mathbb{Q}(i)$
whereas $\mu_8\setminus\mu_4\subset(1+i)\mu_4/\sqrt 2$. Because $\sqrt 2\notin\mathbb{Q}(i)$, we have
$\zeta\in\mu_4$---equivalently $g\in\mathcal H$---if and only if $j-m$ is even, i.e., $\pi\equiv j\pmod 2$.
\end{proof}

As a concrete illustration of one transition in \Cref{eq:transition}, choosing $x=1$ (from the restricted plane
$\{1,2\}$ on $a$) and $y=4$ (from $\{4,8,12\}$ on $b$) at step~1 maps the two triples to $(1,7,6)$ and $(4,13,9)$
before sorting; both have odd inversion parity so $\pi$ stays $0$, the denominator factors are $1\oplus 2$,
$4\oplus 8$, and $4\oplus 12$, and the sorted $a$-triple becomes $(1,6,7)$.

\subsection{Recurrence trace and independent matrix verification}

\Cref{tab:degree} records the state counts and origin entries across all 14 steps of the $\F_{64}$ recurrence
\eqref{eq:recurrence} for the alternating pattern.

\begin{table}[t]
\caption{Step-by-step trace of the $\F_{64}$ recurrence \eqref{eq:recurrence} for the alternating 14-CNOT
pattern, running from output to input. Key counts include keys with zero accumulated value; the final two columns give
elements of $\F_{64}$ as six-bit integers (absent keys equal $0$).}
\label{tab:degree}
\begin{ruledtabular}
\begin{tabular}{ccrcc}
Step $j$ & Pair & Keys & $F_j(S^\circ,0)$ & $F_j(S^\circ,1)$ \\
\colrule
1 & $ab$ & 6 & 0 & 0 \\
2 & $bc$ & 36 & 0 & 0 \\
3 & $ab$ & 252 & 0 & 0 \\
4 & $bc$ & 1{,}433 & 23 & 0 \\
5 & $ab$ & 5{,}724 & 0 & 21 \\
6 & $bc$ & 11{,}557 & 41 & 0 \\
7 & $ab$ & 13{,}369 & 0 & 38 \\
8 & $bc$ & 13{,}420 & 4 & 12 \\
9 & $ab$ & 13{,}440 & 42 & 63 \\
10 & $bc$ & 13{,}440 & 37 & 52 \\
11 & $ab$ & 13{,}440 & 14 & 18 \\
12 & $bc$ & 13{,}440 & 5 & 43 \\
13 & $ab$ & 13{,}440 & 53 & 3 \\
14 & $bc$ & 13{,}440 & 54 & 54 \\
\end{tabular}
\end{ruledtabular}

\end{table}

As an independent check that relies neither on the parity rule of \Cref{lem:phase} nor on the field $\F_{64}$, we
verified the degree directly using exact Gaussian-integer matrices over $\F_2[t]/(t^8+t^4+t^3+t^2+1)$ (with the same
six basis values $1,t,\dots,t^5$). For each reachable triple $S$, we store the first scaled product $V_S$ reaching $S$
from $V_{S^\circ}=I_8$ by multiplying by $I+iP_xP_y$ (omitting $1/\sqrt 2$). Since each factor is $\sqrt 2$ times a
unitary, every matrix entry has modulus at most $2^7$ and all intermediate traces remain exact Gaussian integers below $2^{20}$.
Whenever a transition reaches $S'$ with product $W$, \Cref{lem:stabilizer} guarantees $V_{S'}^\dagger W$ is a positive
multiple of $\zeta h$ ($\zeta\in\mu_8$, $h\in K$). Selecting a Pauli string $P_v$ with
$z=\tr(V_{S'}^\dagger WP_v)\neq 0$, any nonzero $\tr(hP_v)$ lies on a real or imaginary axis (since $\tr(u)\in\R$ and
$\tr(u\sigma)\in i\R$ for $u\in\SU(2)$), so $\zeta\in\mu_4$ holds if and only if $z$ lies on a coordinate axis, while
the other sheet satisfies $|\operatorname{Re}z|=|\operatorname{Im}z|>0$.

In this independent computation, the nonlocal product and origin sum encode as $198$ and $163$ in
$\F_2[t]/(t^8+t^4+t^3+t^2+1)$, whose product is again $1$. Moreover, evaluating \Cref{lem:degree} at every one of the
6{,}720 terminal triples on both sheets reproduces $\deggg f=1$ throughout, while two rank-deficient control patterns
containing three consecutive CNOTs on one pair give $0$ as required. Finally, because the two plane restrictions
correspond to the pairing $z_1z_4$ in \Cref{eq:pairing}, we cross-checked the matrix computation against the general
pairing recurrence across 13 distinct 14-CNOT patterns (nine without consecutive repetitions), obtaining exact
agreement on all 13 (five nonzero).

\section{Certified numerical synthesis with 14 CNOTs}
\label{app:angles}

\Cref{thm:fourteen} guarantees exact angles for the alternating nearest-neighbor circuit of \Cref{fig:pattern} but does
not provide them, and numerical fits
\cite{ashhab2022numerical,ashhab2024quantum,wierichs2025unitary,gomathi2026gradient} terminate with small nonzero
residuals. This appendix computes the angles with a standard damped Gauss--Newton search and then certifies, by a
high-precision contraction check, that an exact solution lies nearby, which is possible when the Jacobian has full rank.

\subsection{Parametrization and optimization}

\begin{figure}[t]
\centering
\input{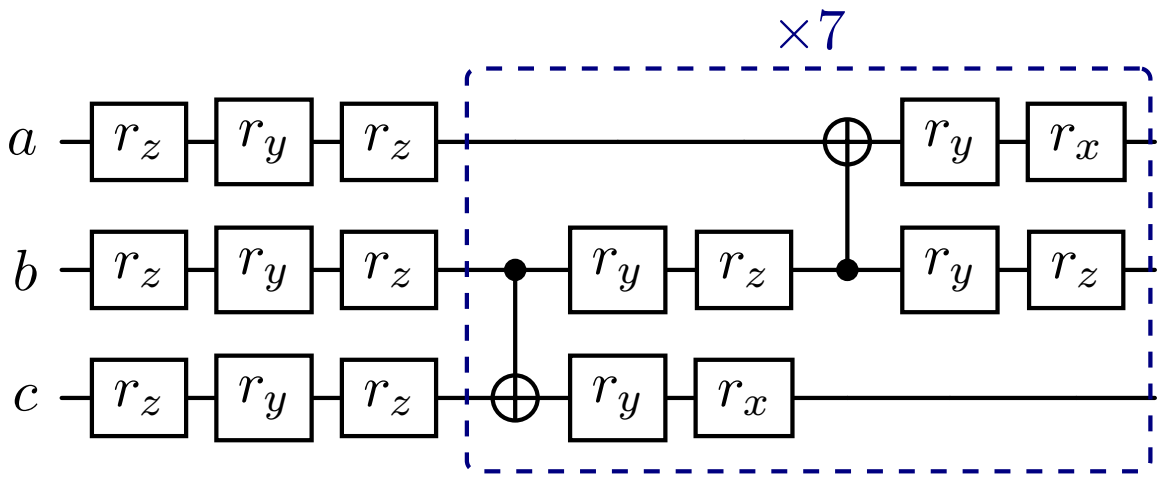}
\caption{Minimal 65-angle parametrization ($9+7\cdot 8$) of the alternating 14-CNOT circuit, where
$r_x,r_y,r_z$ denote single-qubit Pauli rotations.}
\label{fig:cell}
\end{figure}

We fix the 65-angle circuit of \Cref{fig:cell}: an initial $r_z,r_y,r_z$ layer on each qubit, followed by 14
alternating CNOTs on $(b,c)$ and $(b,a)$ controlled by $b$, each followed by $r_y,r_z$ on the control and $r_y,r_x$ on
the target (where $r_\sigma(\theta)=e^{-i\theta\sigma/2}$). Because control-$Z$, target-$X$, and spectator rotations
commute across a CNOT, every circuit with this pattern reduces to \Cref{fig:cell} up to global phase. Pushing all
CNOTs to the input rewrites the unitary as $W(x)=e^{-ix_{64}P_{64}/2}\cdots e^{-ix_0P_0/2}C_0$ for fixed signed Pauli
strings $P_k$ and a fixed Clifford $C_0$.

Given $U\in\U(8)$, we normalize to $V\in\SU(8)$ (multiplying by a random eighth root of unity) and minimize
$g(x)=\|W(x)-V\|_{\mathrm F}^2/8$ from uniform starts in $[-\pi,\pi]^{65}$. Setting $M(x)=W(x)V^\dagger$, the
residual vector $r(x)\in\R^{63}$ with entries $-\operatorname{Im}\tr(P_vM)/8$ ($P_v\neq I_8$) gives
$\nabla g=2J^{\mathsf T}r$, where the $63{\times}65$ matrix $J$ has entries
$\operatorname{Re}\tr(P_v\widetilde P_k)/16$ ($\widetilde P_k$ being $P_k$ conjugated by rotations to its left) and
coincides with $Dr$ at any solution. We take Levenberg--Marquardt steps $-(J^{\mathsf T}J+\mu I)^{-1}J^{\mathsf T}r$
with Armijo-controlled damping $\mu>0$, restarting with an increasing step budget if the gradient stalls with
$g>10^{-10}$, and terminating when $g<10^{-24}$. Near the identity, where $J$ is singular and stalls occur close to
$V$, we write $W(x)^\dagger V=e^{s_*L}$ ($\|L\|_{\mathrm F}=1$) and continue along $W(y)=W(x)e^{sL}$ as $s$ decreases
from $\max(0.05,2s_*)$ to $s_*$ using polynomial extrapolation.

In exact arithmetic, this search reaches any positive tolerance with probability one for every target: by
\Cref{thm:fourteen}, $g$ vanishes in $[-\pi,\pi]^{65}$ for at least one eighth root of unity; because $\nabla g$ is
globally Lipschitz, $\mu$ remains bounded between positive constants so the steps stay uniformly gradient-related; and
the \L{}ojasiewicz inequality for analytic cost functions \cite{absil2005convergence} ensures that every start in a
sufficiently small neighborhood of a zero converges to $g=0$ without stalling above $10^{-10}$.

\subsection{Contraction-based exactness certificate}

To certify that an exact solution exists near a computed point $x_0$, we fix two of the 65 angles via pivoted QR
factorization. Denoting the remaining 63 variables by $x$, the $63{\times}63$ Jacobian block at $x_0$ by $J$, a
floating-point inverse by $\Lambda$, $M_0=M(x_0)$, and $\rho=2|\Lambda r(x_0)|$, we verify
\begin{equation}\label{eq:certificate}
\begin{aligned}
\|I-\Lambda J\|_{\mathrm F}+\|\Lambda\|_{\mathrm F}\bigl(\tfrac32\|M_0-I\|_{\mathrm F}
+\tfrac{63}4\rho\bigr)&\le\tfrac12,\\
\|M_0-I\|_{\mathrm F}+4\rho&\le\tfrac12.
\end{aligned}
\end{equation}
Parseval's identity in the Pauli basis bounds $\|Dr(x_0)-J\|_{\mathrm F}\le\tfrac12\sqrt{63/8}\,\|M_0-I\|_{\mathrm F}$,
and every second derivative of $M$ has operator norm at most $1/4$, so $Dr$ varies by at most $\tfrac{63}4\rho$ on the
closed ball $B_\rho(x_0)$. The first inequality of \Cref{eq:certificate} thus ensures that $\Lambda$ is invertible and
that the Newton map $\Phi(x)=x-\Lambda r(x)$ contracts $B_\rho(x_0)$ into itself by factor $1/2$, guaranteeing a unique
root $r(x_*)=0$ in $B_\rho(x_0)$. The second inequality guarantees $\|M(x_*)-I\|\le 1/2$ (since $M$ varies by at most
$\tfrac12\sqrt{63}\,|\delta x|$); combined with $r(x_*)=0$, the skew-Hermitian part of $M(x_*)$ is scalar, forcing all
eigenvalues of $M(x_*)$ to coincide and hence $M(x_*)=I$ by $\det M(x_*)=1$.

We evaluate all norms in \Cref{eq:certificate} to 55 decimal digits using mpmath \cite{mpmath} (projecting
the floating-point target onto $\SU(8)$ at the same precision), applying high-precision $\Phi$-corrections if needed.
Across 200 Haar-random targets, the search succeeded in one or two starts, and all 200 solutions were certified, proving
that an exact solution lies within Euclidean distance $1.1{\times}10^{-11}$ of the computed angles in every case. Where $J$ is rank-deficient, the certificate does not apply:
across the 19 structured targets of \Cref{tab:special}, the search converged on the first start,
but only the random block-diagonal gate $\diag(\U(4),\U(4))$ had full rank 63 (the others had ranks 34--56). Near the identity,
optimization degrades sharply: five targets at distance $10^{-3}$ required between 92 and 247 starts.

\section{Proof of parameter-deficiency exclusions}
\label{app:excluded}

This appendix proves \Cref{prop:excluded}. \Cref{tab:taxonomy} breaks the classification of \Cref{sec:taxonomy} down by
the result that decides each pattern, with an example of each kind.

\begin{table}[t]
\caption{Breakdown of the classification of all $3^{14}$ patterns of 14 CNOTs in \Cref{fig:taxonomy} by the result that
decides them. Letters \texttt{x}, \texttt{y}, \texttt{z} denote CNOTs on $ab$, $bc$, $ac$; a repetition is a pair of
consecutive CNOTs on one of them. Patterns related by wire permutation or time reversal form one class; the final column
counts patterns restricted to the linear nearest-neighbor pairs $ab$ and $bc$.}
\label{tab:taxonomy}
\scriptsize\setlength{\tabcolsep}{2.3pt}
\begin{ruledtabular}
\begin{tabular}{lllrrrr}
Status & Reason & Example & Patterns & Share (\%) & Classes & On a line \\
\colrule
Universal & No two in a row on one pair, \Cref{thm:lists} & \texttt{xyxyxyxyxyxyxy} & 24{,}576 & 0.51 & 2{,}080 & 2 \\
 & One repetition, \Cref{cor:repetition} & \texttt{xxyxyxyxyxyxyx} & 159{,}744 & 3.34 & 13{,}344 & 26 \\
 & Two repetitions, by \Cref{eq:pairing} & \texttt{xxyyxyxyxyxyxy} & 362{,}904 & 7.59 & 30{,}285 & 110 \\
\colrule
Not universal & \Cref{prop:excluded}(i) & \texttt{xxxyxyxyxyxyxy} & 3{,}255{,}993 & 68.07 & 271{,}674 & 15{,}164 \\
 & \Cref{prop:excluded}(ii) & \texttt{xxyxxyxxyxyxyx} & 21{,}696 & 0.45 & 1{,}824 & 122 \\
 & \Cref{prop:excluded}(iii), but not (ii) & \texttt{xxyxxyxyyxyyxy} & 960 & 0.02 & 84 & 14 \\
\colrule
Open & None of the above & \texttt{xxyyxxyyxxyyxx} & 957{,}096 & 20.01 & 80{,}019 & 946 \\
\colrule
All patterns &  &  & 4{,}782{,}969 & 100.00 & 399{,}310 & 16{,}384 \\
\end{tabular}
\end{ruledtabular}

\end{table}

\begin{proof}[Proof of \Cref{prop:excluded}]
Any 14-CNOT pattern carries $4\cdot 14+9=65$ parameters. In case~(i), three consecutive CNOTs and the
intervening local gates form a general two-qubit unitary, carrying nine nonlocal parameters instead of twelve and
leaving at most 62 parameters. In cases~(ii) and (iii), we exhibit three linearly independent infinitesimal parameter
directions at a generic circuit that leave the synthesized unitary unchanged to first order; the derivative then has
rank at most $65-3=62$, so the image in $\PU(8)$ has measure zero by Sard's theorem.

Call two consecutive CNOTs on one pair together with surrounding single-qubit gates a \emph{double gate} $T\in\SU(4)$.
By \cite[Proposition~III.3]{shende2004recognizing}, $T$ is a double gate iff $\operatorname{Im}\tau(T)=0$, a single
real constraint. Hence for a Hermitian two-qubit generator $M$ on the same pair, infinitesimal variations
$T\mapsto e^{i\epsilon M}T$ or $Te^{i\epsilon M}$ are realized within the double-gate manifold whenever $M$ satisfies
one real linear equation. Write single CNOTs as $C(P,Q)$ per \Cref{eq:entangler}.

\emph{Three directions per \texttt{*}.} Suppose a single CNOT $C(P,Q)$ on $bc$ separates two double gates $T_1,T_2$ on
$ab$. Every operator $AP$ with $A\in V_a$ commutes with $C(P,Q)$, so the opposite shifts
$T_1\mapsto e^{i\epsilon AP}T_1$ and $T_2\mapsto T_2e^{-i\epsilon AP}$ cancel identically in $T_2C(P,Q)T_1$, yielding a
three-dimensional space of compensating variations (and similarly for a CNOT on $ac$ with $a,b$ interchanged). In
case~(ii), two \texttt{*} sites supply six directions subject to three double-gate constraints, leaving at least
$6-3=3$ null directions.

\emph{Seventh direction in case~(iii).} Here two \texttt{*} sites give six directions across four double gates; we
construct one additional independent direction acting on the inner double gates $T_2,T_3$ (and possibly an intervening
CNOT), leaving at least $7-4=3$ null directions. Let $C(P,Q)$ be the first CNOT after $T_2$, acting on $bc$.
\begin{itemize}
\item For \texttt{yz}, the second CNOT is $C(A,G)$ on $ac$; both CNOTs commute with $AP$ on $ab$, which transfers
directly between $T_2$ and $T_3$.
\item For \texttt{yx}, the second CNOT is $C(A,B)$ on $ab$. Choosing $R\in V_b$ orthogonal to both $P$ and $B$, the
three-body operator $N=ARQ$ anticommutes with both $PQ$ and $AB$, giving
\begin{equation}\label{eq:threebody}
C(P,Q)^\dagger N\,C(P,Q)=A\,(iRP),\qquad
C(A,B)\,N\,C(A,B)^\dagger=(iBR)\,Q,
\end{equation}
which act on $ab$ and $bc$ respectively. Inserting $e^{-i\epsilon N}e^{i\epsilon N}$ between the two CNOTs thus
perturbs only $T_2$ (on $ab$) and $T_3$ (on $bc$).
\item For \texttt{yxy} and \texttt{yxz}, let the middle CNOT be $C=C(A,B)$ on $ab$. The first CNOT commutes with $AP$,
and the third commutes with $D=AP'$ (if on $bc$ with $b$-axis $P'$) or $D=A'B$ (if on $ac$ with $a$-axis $A'$).
Pushing $e^{i\epsilon sAP}$ from $T_2$ and $e^{i\epsilon tD}$ from $T_3$ onto $C$ shifts $C$ by
$i\epsilon(sCAP+tDC)$. Components of $P,P'$ orthogonal to $B$ and of $A'$ orthogonal to $A$ convert into local
rotations adjacent to $C$ (e.g., $CAE=(iBE)C$ for $E\perp B$), leaving a single scalar multiple of $AB\,C$ linear in
$(s,t)$, which vanishes for a nontrivial $(s,t)\neq 0$.
\end{itemize}

In all cases, the constructed directions are linearly independent because each modifies a distinct double gate by an
entangling two-qubit generator that local gates at a generic circuit cannot absorb.
\end{proof}

\section{Empirical 15-CNOT variant}
\label{app:fifteen}

\begin{figure}[t]
\centering
\resizebox{0.97\textwidth}{!}{\input{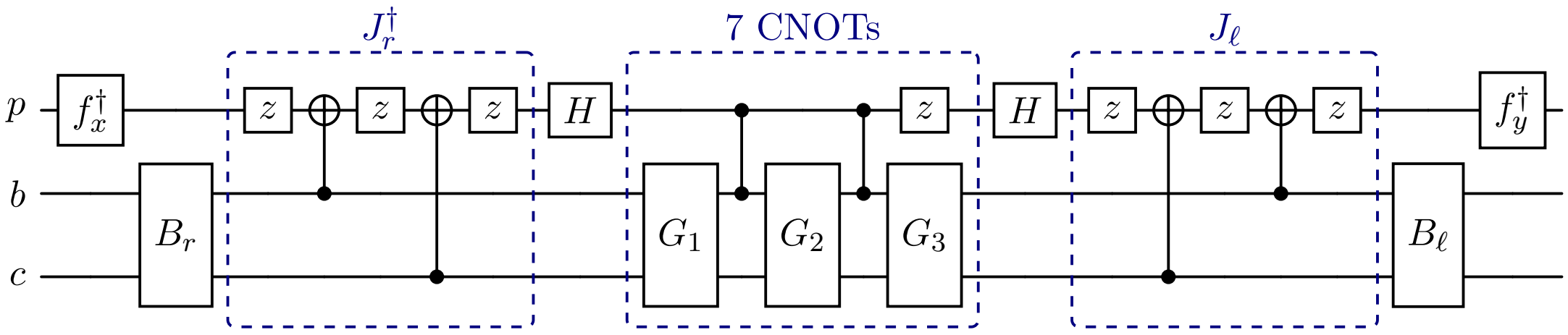}}
\caption{Empirical 15-CNOT variant of \Cref{fig:template}. When $\mathcal K_0^\dagger\mathcal K_1$ also has a
paired spectrum, $G_0$ and the first CZ gate drop out of \Cref{prop:eight}, reducing $\mathcal K$ from 8 CNOTs to
7 ($2+2+7+2+2=15$).}
\label{fig:fifteen}
\end{figure}

The two paired-spectrum conditions behind \Cref{thm:sixteen} leave two of the four real pivot-frame parameters free.
Imposing a third spectral condition saves 1 additional CNOT in the block-diagonal core $\mathcal K$, yielding the
15-CNOT template of \Cref{fig:fifteen}. Whether this three-equation system admits a solution for every
$U\in\U(8)$ remains open.

\emph{Saved CNOT.} In the proof of \Cref{prop:eight}, the first reflection $R_1$ serves solely to ensure that $TR_1$
has eigenvalues $e^{\pm iu},e^{\pm iv}$. Whenever $K_0^\dagger K_1$ already has a paired spectrum, choosing $\varphi$
so that $T=e^{-i\varphi}K_0^\dagger K_1$ has eigenvalues $e^{\pm iu},e^{\pm iv}$ allows setting $T'=T$ directly,
giving $T=R_3R_2$ and
\begin{equation}\label{eq:seven}
K_0=G_3G_2G_1,\qquad K_1=e^{i\varphi}\,G_3\Pi G_2\Pi G_1.
\end{equation}
With two CZ gates plus $1+2+2$ CNOTs for $G_1,G_2,G_3$, $\diag(K_0,K_1)$ takes 7 CNOTs instead of 8. Because
the outer rotations $D(-t_r)$ and $D(-t_\ell)$ absorbed into $\mathcal K$ merely conjugate
$\mathcal K_0^\dagger\mathcal K_1$, they preserve its spectrum, yielding $2+2+7+2+2=15$ CNOTs (\Cref{fig:fifteen}).

\emph{Three spectral conditions and empirical performance.} Requiring paired spectra for $V$, $W$, and
$\mathcal K_0^\dagger\mathcal K_1$ imposes three real equations on four real frame parameters (alongside discrete
choices of eigenvalue ordering in \Cref{lem:outer} and signs in $Q$), generically cutting out solution curves. Solving
these three equations by Newton's method from random frames (and at 50-digit precision near singular structured gates)
synthesized all 15{,}619 benchmark targets of \Cref{sec:numerics} with at most 15 CNOTs (using the closed form of
\Cref{sec:controlled} on rank-$\le 2$ targets) and entry errors below $10^{-12}$. The median runtime on Haar-random
targets was about twice that of \Cref{alg:sixteen}, though some near-singular structured targets required many
high-precision starts and took far longer.

\emph{Existence question.} Although \Cref{thm:fourteen} guarantees 14-CNOT universality, it does not imply
universality of the structured 15-CNOT template in \Cref{fig:fifteen}, nor does the cubic invariant $N$ of
\Cref{thm:sixteen} track the third condition. By compactness, the solvable unitaries form a closed subset of $\U(8)$,
so any counterexamples would form an open set of positive Haar measure. Succeeding on all 2{,}000 independent
Haar-random draws places an upper bound of $0.15\%$ on any exceptional measure at $95\%$ confidence; proving that the
exceptional set is empty would sharpen \Cref{thm:sixteen} to 15 CNOTs.

\end{document}